\documentclass[12pt,letterpaper]{article}
\usepackage[T1]{fontenc}
\usepackage[margin=1in]{geometry}
\usepackage{amsmath,amssymb,amsthm,mathtools,txfonts,microtype}
\usepackage{xcolor,graphicx,booktabs,array,tikz}
\newcolumntype{L}[1]{>{\raggedright\arraybackslash}p{#1}}
\usetikzlibrary{arrows.meta,positioning,calc,fit,backgrounds}
\usepackage{caption,needspace,placeins,tocloft}
\usepackage[numbers,sort&compress]{natbib}

\usepackage[colorlinks=true,allcolors=blue!65!black,bookmarksdepth=2]{hyperref}
\newcommand{\doi}[1]{doi: \begingroup\urlstyle{rm}\href{https://doi.org/#1}{\nolinkurl{#1}}\endgroup}
\hypersetup{pdftitle={Attaining the limits of quantum hypothesis testing: Optimal errors up to constant factors},pdfauthor={Arick Grootveld and Mark M. Wilde}}
\numberwithin{equation}{section}
\newtheorem{theorem}{Theorem}[section]
\newtheorem{lemma}[theorem]{Lemma}
\newtheorem{proposition}[theorem]{Proposition}
\newtheorem{corollary}[theorem]{Corollary}
\theoremstyle{definition}

\theoremstyle{remark}

\newenvironment{standalonestatement}{\par\Needspace{5\baselineskip}\addvspace{.5\baselineskip}}{\par\addvspace{.5\baselineskip}}
\newcommand{\Tr}{\operatorname{Tr}}
\newcommand{\supp}{\operatorname{supp}}

\newcommand{\spanof}{\operatorname{span}}

\newcommand{\Prob}{\mathbb P}
\newcommand{\E}{\mathbb E}
\newcommand{\ind}{\mathbf 1}
\newcommand{\eps}{\varepsilon}
\newcommand{\Dht}{D_{\mathrm H}}
\newcommand{\ket}[1]{\lvert #1\rangle}
\newcommand{\bra}[1]{\langle #1\rvert}
\newcommand{\proj}[1]{\ket{#1}\!\bra{#1}}
\newcommand{\braket}[2]{\langle #1|#2\rangle}
\newcommand{\norm}[1]{\left\|#1\right\|}
\definecolor{retain}{HTML}{245D75}
\definecolor{loss}{HTML}{884A23}
\definecolor{pale}{HTML}{EFF5F7}
\allowdisplaybreaks[2]
\ifdefined\pdfglyphtounicode
  \InputIfFileExists{glyphtounicode-cmex.tex}{}{}
  \pdfglyphtounicode{nequal}{2260}
  \pdfglyphtounicode{nelement}{2209}
  \pdfglyphtounicode{colonequal}{2254}
  \ifdefined\pdfliteral
    \ifnum\pdfoutput>0\relax
      \let\originalmapsto\mapsto
      \let\originallongmapsto\longmapsto
      \newcommand{\copymappingarrow}[2]{\mathrel{%
        \pdfliteral direct {/Span << /ActualText <FEFF#1> >> BDC}%
        #2\pdfliteral direct {EMC}}}
      \renewcommand{\mapsto}{\copymappingarrow{21A6}{\originalmapsto}}
      \renewcommand{\longmapsto}{\copymappingarrow{27FC}{\originallongmapsto}}
    \fi
  \fi
\fi
\begin{document}
\begin{center}
{\LARGE\bfseries Attaining the limits of quantum hypothesis testing: Optimal errors up to constant factors\par}
\vspace{0.95em}{\large Arick Grootveld\textsuperscript{1} and Mark M. Wilde\textsuperscript{2}\par}
\vspace{0.2em}{\small\itshape
\textsuperscript{1}College of Engineering \& Computer Science and\\ Institute for Quantum  Information Sciences, Syracuse University\\
\textsuperscript{2}School of Electrical and Computer Engineering,\\
Cornell University, Ithaca, New York 14853, USA\par}
\end{center}

\begin{abstract}
Quantum Stein's lemma concerns distinguishing two quantum states by making use of many identical copies of them. One constrains the probability of rejecting the first state when it was prepared and minimizes the probability of accepting it when the second was prepared. The negative logarithm of this minimum has a leading term linear in the number of copies and a known square-root correction. For every fixed error tolerance in $(0,1)$, we prove that the next term in the negative logarithm of the minimized error probability is one-half the logarithm of the number of copies, with a bounded remainder. Our achievable bound matches the known converse for every fixed finite-dimensional pair of quantum states with finite relative entropy and positive relative entropy variance. For noncommuting states, the measurement resolves the shared permutation symmetry and then performs one binary test. The proof uses Schur--Weyl duality, a spectral shift for the second state, and elementary trace inequalities. The key estimate holds uniformly over the decision threshold and is sharp enough to determine the error probability up to constant factors.
\end{abstract}

{\small\tableofcontents}

\section{Introduction}\label{sec:introduction}
\subsection{Background and motivation}
A laboratory receives $n$ quantum systems, all prepared in the same unknown state. The state is known to be either $\rho$ or $\sigma$. A joint binary measurement must decide which preparation was used. If the probability of rejecting $\rho$ when it was prepared is constrained to be at most $\eps$, what is the smallest probability of accepting $\rho$ when $\sigma$ was prepared?

Quantum Stein's lemma answers this question at the exponential scale: for each fixed $0<\eps<1$, the optimal second error probability decays at a rate given by the Umegaki relative entropy $D(\rho\Vert\sigma)$ \cite{HiaiPetz1991,OgawaNagaoka2000,Umegaki1962}. A finite experiment also depends on the corrections to this exponential rate. Tomamichel and Hayashi \cite{TH13} and Li \cite{Li14} independently identified the correction proportional to $\sqrt n$, determined by the relative entropy variance and the prescribed error probability, with an $O(\log n)$ remainder. Datta, Pautrat, and Rouz\'e \cite{DPR16}, Oskouei, Mancini, and Wilde \cite{OMW19}, and Pautrat and Wang \cite{PW23} developed related constructions and extensions.

The next correction is logarithmic. In classical hypothesis testing, the term $\tfrac12\log n$ arises because only a fraction of order $n^{-1/2}$ of the probability distribution lies within a fixed distance of the likelihood threshold \cite{Strassen,Hayashi2018}; see also \cite{PPV10,Hayashi09} for related finite-blocklength coding and second-order information-spectrum analyses. The same reasoning applies immediately to commuting quantum states. For noncommuting states, a classical likelihood distribution still describes the first two moments, but its threshold test need not be a physical measurement on the original system. Constructing a measurement with the required prefactor is the remaining issue.

On the achievable side, Li's bound reaches the first two terms with a bounded loss \cite[Theorem~5]{Li14}. The small-deviation achievability formula of Lizarribar-Carrillo, Vazquez-Vilar, and Koch has the same order \cite[Eq.~(57)]{LVK26}. Cheng conjectured the additional positive half-logarithmic term \cite[Eq.~(18)]{Cheng23}, and Cheng and Liu established the matching converse \cite[Proposition~6.7]{CL26}. We give an explicit measurement and a proof of the positive half-logarithmic achievability term for every fixed finite-dimensional pair with support inclusion and positive relative entropy variance.

\subsection{Summary of results}
Theorem~\ref{thm:third-order} proves that the hypothesis-testing relative entropy satisfies
\begin{equation}
\Dht^\eps(\rho^{\otimes n}\Vert\sigma^{\otimes n})
=nD(\rho\Vert\sigma)+\sqrt{nV(\rho\Vert\sigma)}\,\Phi^{-1}(\eps)
+\frac12\log n+O(1).
\label{eq:intro-expansion}
\end{equation}
Throughout this paper, $\log$ denotes $\log_2$.
Here $\Dht^\eps$ is the negative logarithm of the minimum second error probability, defined in \eqref{eq:hypothesis-testing-relative-entropy}, and $\Phi^{-1}$ is the standard normal quantile. The quantities $D(\rho\Vert\sigma)$ and $V(\rho\Vert\sigma)$ are the relative entropy and its variance, defined in \eqref{eq:relative-entropy}--\eqref{eq:relative-variance}. The assumptions are support inclusion, positive variance, and fixed finite dimension. The result includes repeated eigenvalues, rank-deficient $\rho$, and zero overlaps between eigenvectors. The remainder is uniform for $\eps$ in a compact subinterval of $(0,1)$.

Together with the converse of Cheng and Liu \cite{CL26}, our achievability
bound closes the remaining gap in the fixed-error expansion through
logarithmic order. Equation~\eqref{eq:intro-expansion} determines every
term that diverges with $n$, leaving only a bounded remainder.
Corollary~\ref{cor:optimal-error-factors} expresses this precision directly
in terms of the optimal second error probability
$\beta_n^\star(\eps)$: it is determined up to multiplicative constants
independent of $n$. Corollary~\ref{cor:sample-complexity} determines the
minimum number of copies $n_\star(\eps,\delta)$ needed to make the two
error probabilities at most $\eps$ and $\delta$, respectively, up to an
additive constant as $\delta$ tends to zero. This refines the asymmetric
sample-complexity bounds of Cheng, Datta, Liu, Nuradha, Salzmann, and
Wilde \cite{SampleComplexity25}. Related sample-complexity results for
channel discrimination and symmetric state discrimination are given
in \cite{NuradhaWilde25,NBHWX26}; their operational settings differ
from the fixed first-error constraint considered here.

The sharper testing bound also strengthens communication achievability.
The one-shot coding bounds of Cheng \cite{Cheng23,ChengQuantum26} and Can and Wilde
\cite{CanWilde26} give lower bounds on logarithmic message or
entanglement dimensions with a bounded remainder for classical,
entanglement-assisted classical, and quantum communication at a fixed
admissible input with positive variance.
These consequences extend the hypothesis-testing and second-order
approaches of \cite{WangRenner12,DattaTomamichelWilde16,QiWangWilde18,
BeigiDattaLeditzky16,TomamichelBertaRenes16}.
The testing term also sharpens the reliability part of private
communication bounds \cite{WildePrivate17,WildeTomamichelBerta17}.
Recent testing-based convex-splitting bounds provide a further
connection to private communication and one-way secret key
distillation \cite{WildeConvex26}.
Section~\ref{sec:communication-consequences} explains the substitution
and the task-dependent error and secrecy costs. In particular, the
logarithmic correction in testing does not transfer unchanged to a
coding rate.

The proof constructs a test with two separate bounds. For every real threshold $a$, its rejection probability under $\rho^{\otimes n}$ is at most the Nussbaum--Szko{\l}a threshold probability plus $O(n^{-1/2})$, while its acceptance probability under $\sigma^{\otimes n}$ is at most $C2^{-a}/\sqrt n$; see Proposition~\ref{prop:central-errors}. A constant shift of $a$ then enforces the prescribed first error probability. Keeping the two error bounds separate prevents the classical threshold probability from being multiplied by an unwanted constant.

For noncommuting states, our test has a simple
structure: apply the Schur transform $U_n$, measure its label $\lambda$,
and perform one binary Neyman--Pearson test on the retained part of the
representation register $\mathcal U_\lambda$; see
\eqref{eq:Schur-decomposition}, \eqref{eq:physical-effect}, and
Figure~\ref{fig:measurement-circuit}. Efficient Schur circuits and
recent streaming constructions make the symmetry reduction constructive
\cite{BCH06,BCH07,CMT24,BurchardtEtAl25}. The use of representation
theory in Stein testing goes back to Hayashi \cite{Hayashi02}; the
new conclusion here is the sharp performance of the stated test.
The usual binary-testing formula
and the inequality of Audenaert et al.~\cite{ACM07} bound its weighted
error by a sum of trace overlaps. Lemma~\ref{prop:compressed-test}
bounds that sum by $C_{\mathrm{av}}/\sqrt n$, with a constant independent
of the threshold. This averaged estimate is the main new step.

Schur--Weyl duality gives an exact common block decomposition of both
tensor-power states. Conditional on a label with positive probability under $\rho^{\otimes n}$,
the multiplicity register is the same maximally mixed state under
both hypotheses. The testing problem therefore reduces to the
representation register without an approximation factor. This precision
matters because a factor polynomial in $n$ in the second error probability
would change the logarithmic term. Within the representation registers,
ordered collective transitions give geometric bounds on two
square-root traces.
Averaging those bounds in the original product state requires only a
collective variance of order $n$. Weighted Cauchy--Schwarz then gives
the desired inverse-square-root factor. The tools from representation theory needed to follow the proof are the
Schur--Weyl decomposition and irreducibility; we state the required
properties in Section~\ref{subsec:block-reduction}.

\subsection{Paper organization}
\begin{figure}[!t]
\centering
\includegraphics[width=\textwidth]{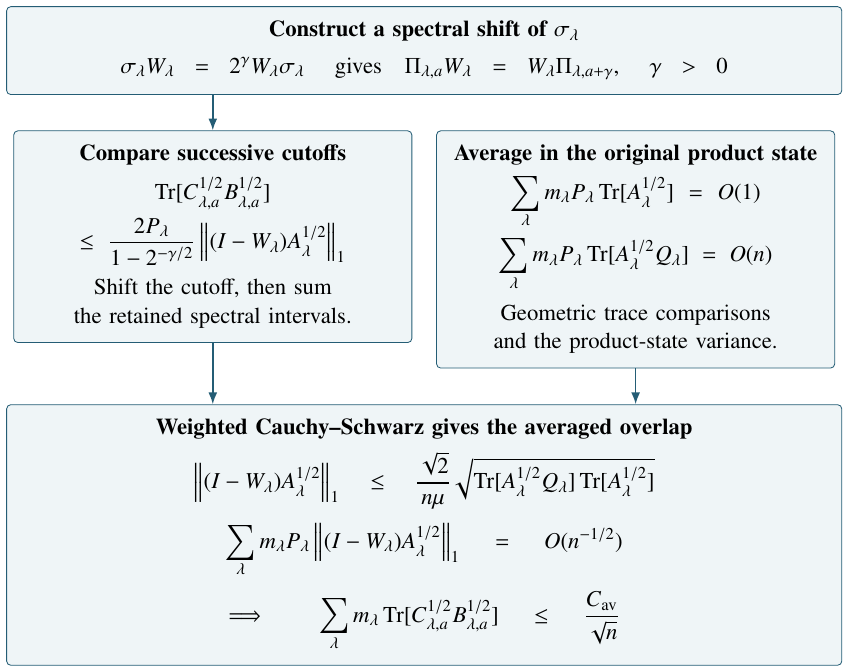}
\caption{Guide to the averaged overlap bound in
Lemma~\ref{prop:compressed-test}. The normalized $\rho$ block
$A_\lambda$ is defined in \eqref{eq:shift-normalized-block}, the
polar contraction $W_\lambda$ in \eqref{eq:block-polar-transition},
the constants $\mu,\gamma$ in \eqref{eq:block-active-transition},
and the centered square $Q_\lambda$ in
\eqref{eq:block-centered-square-definition}.
All sums in the figure run over labels with $P_\lambda>0$.
The cutoff estimate \eqref{eq:block-shift-overlap} bounds
$\Tr[C_{\lambda,a}^{1/2}B_{\lambda,a}^{1/2}]$ by a constant times
$P_\lambda\norm{(I-W_\lambda)A_\lambda^{1/2}}_1$.
The product variance and the two trace comparisons control the
weighted sum of these trace-norm changes by Cauchy--Schwarz.
The constants implicit in $O(1)$ and $O(n)$ depend only on the fixed
states and dimension.}
\label{fig:proof-guide}
\end{figure}

Section~\ref{sec:testing} states the testing problem, the main theorem,
and the error-probability and sample-complexity corollaries. It also
develops the scalar probability estimates used in the proof. \mbox{Sections}~\ref{subsec:block-reduction}--\ref{subsec:averaging}
give the Schur decomposition, the measurement, and the two error
bounds conditional on the averaged overlap lemma.
Section~\ref{subsec:large-small} bounds a compressed overlap by the
change under a spectral shift. Section~\ref{subsec:compressed-estimate}
constructs that shift and reduces the change to a collective second
moment. Section~\ref{subsec:trace-comparison} proves the two trace
comparisons and completes the averaged estimate;
Figure~\ref{fig:proof-guide} guides this part of the proof.
Section~\ref{sec:communication-consequences} derives the communication
consequences, and Section~\ref{sec:discussion} concludes.
Appendix~\ref{app:converse} gives a short proof of the known converse.
Appendix~\ref{app:sample-complexity} proves the sample-complexity
expansion in Corollary~\ref{cor:sample-complexity}.

The prerequisites needed to understand our paper are standard quantum hypothesis testing
\cite{Wilde2017,KLW26}, the stated Schur--Weyl decomposition, and
elementary matrix analysis. 

\section{Testing problem and the logarithmic correction}\label{sec:testing}
We first specify the measurement convention and the quantities in the expansion. We then identify the particular error estimate that suffices for achievability. A scalar upper-tail estimate explains the desired factor $n^{-1/2}$; the general quantum construction follows in Section~\ref{sec:achievability}.

\subsection{States, measurements, and information quantities}\label{subsec:definitions}
The laboratory holds $n$ quantum systems each of dimension $d$, whose state is either $\rho^{\otimes n}$ or $\sigma^{\otimes n}$.  We first state the definitions for a single pair of states; for $n$ copies, we replace $\rho$ and $\sigma$ by their tensor powers. A binary measurement is specified by the effects $T$ and $I-T$, with $0\leq T\leq I$. Outcome $T$ accepts $\rho$. Its two error probabilities are defined as
\begin{align}
\alpha(T)&\coloneqq\Tr[(I-T)\rho],\label{eq:type-I}\\
\beta(T)&\coloneqq\Tr[T\sigma].\label{eq:type-II}
\end{align}
The optimal second error probability and hypothesis-testing relative entropy
\cite{BuscemiDatta10,BrandaoDatta11,WangRenner12} are defined as
\begin{align}
\beta_\eps(\rho\Vert\sigma)
&\coloneqq\min\big\{\Tr[T\sigma]:0\leq T\leq I,\ \Tr[(I-T)\rho]\leq\eps\big\},\label{eq:optimal-beta}\\
\Dht^\eps(\rho\Vert\sigma)&\coloneqq-\log \beta_\eps(\rho\Vert\sigma).
\label{eq:hypothesis-testing-relative-entropy}
\end{align}

In this paper all logarithms are taken to be  base two, so information quantities are in bits and variances in bits squared. Exponentials with base $e$ are written explicitly. For a vector $x$, $\norm{x}$ denotes its Euclidean norm. We use Dirac notation for Hilbert-space vectors and ordinary notation for classical tuples. For a matrix $X$, $\norm{X}$ denotes its operator norm, $\norm{X}_1\coloneqq\Tr[(X^\dagger X)^{1/2}]$ its trace norm, and $\norm{X}_2\coloneqq\sqrt{\Tr[X^\dagger X]}$ its Hilbert--Schmidt norm. The adjoint is $X^\dagger$. For a self-adjoint operator $X$, $\ind_{\{X\leq bI\}}$ is its spectral projector onto eigenvalues at most $b$.

Assume $\supp\rho\subseteq\supp\sigma$. Restricting the Hilbert space to $\supp\sigma$ changes neither error probability, so we take $\sigma>0$. The Umegaki relative entropy \cite{Umegaki1962} and relative entropy variance \cite{TH13,Li14} are defined as
\begin{align}
D(\rho\Vert\sigma)&\coloneqq\Tr[\rho(\log \rho-\log \sigma)],\label{eq:relative-entropy}\\
V(\rho\Vert\sigma)&\coloneqq\Tr\!\left[\rho\big(\log \rho-\log \sigma-D(\rho\Vert\sigma)I\big)^2\right].
\label{eq:relative-variance}
\end{align}
We assign zero to $\log \rho$ on $\ker\rho$ in these expressions. Any finite assignment on that kernel gives the same two traces.

Unless a different dependence is stated, symbols such as $c,C,C'>0$ denote scalar constants that may depend on the fixed states and dimension but not on $n$. They may change between inequalities. A subscript identifies an additional permitted dependence. We specify the independence from threshold and block parameters at each bound where it is needed. The notation $O(1)$ denotes a quantity bounded in absolute value as $n$ grows, under the stated fixed parameters.

\subsection{A classical score for two quantum states}\label{subsec:score}
To choose a threshold, we need a scalar random variable with mean $D(\rho\Vert\sigma)$ and variance $V(\rho\Vert\sigma)$. The following construction supplies one even when $\rho$ and $\sigma$ do not commute. Its role is to analyze a quantum measurement; measuring both eigenbases successively would be a different experiment.

Choose complete orthonormal eigenbases and write
\begin{align}
\rho&=\sum_i p_i\proj{u_i},&
\sigma&=\sum_j q_j\proj{v_j},\label{eq:state-spectra}\\
P(i,j)&\coloneqq p_i|\braket{u_i}{v_j}|^2,&
Q(i,j)&\coloneqq q_j|\braket{u_i}{v_j}|^2.
\label{eq:NS-distributions}
\end{align}
Both $P$ and $Q$ in \eqref{eq:NS-distributions} are probability distributions. Write $x=(i,j)$ for a pair of eigenvector labels. The
Nussbaum--Szko{\l}a score function \cite{NS09} is defined on
$\supp P$ as
\begin{equation}
z(i,j)\coloneqq\log \frac{P(i,j)}{Q(i,j)}=\log \frac{p_i}{q_j}.
\label{eq:NS-score}
\end{equation}
Let $X$ have probability distribution $P$, and define the random
variable $Z\coloneqq z(X)$. Summing first over either eigenbasis gives
\begin{align}
\E_P Z
&=\sum_i p_i\log p_i-\sum_{i,j}p_i|\braket{u_i}{v_j}|^2\log q_j=D(\rho\Vert\sigma),\label{eq:score-mean}\\
\E_P Z^2
&=\Tr[\rho(\log \rho)^2]+\Tr[\rho(\log \sigma)^2]
-2\Tr[\rho\log \rho\log \sigma]=V(\rho\Vert\sigma)+D(\rho\Vert\sigma)^2.
\label{eq:score-second-moment}
\end{align}
In the second identity, $\rho$ commutes with $\log \rho$, so the two cross terms in the squared operator have equal trace. These identities are the standard moment properties used in second-order quantum hypothesis testing \cite{TH13,Li14}.

For a string $x^n\coloneqq(x_1,\ldots,x_n)\in(\supp P)^n$, define
the deterministic score function
\begin{equation}
s_n(x^n)\coloneqq\sum_{k=1}^n z(x_k)
=\log\frac{P^{\otimes n}(x^n)}{Q^{\otimes n}(x^n)}.
\label{eq:string-score}
\end{equation}
For independent samples $X_1,\ldots,X_n$ from $P$, write
$X^n\coloneqq(X_1,\ldots,X_n)$ and $Z_k\coloneqq z(X_k)$, and define
\begin{equation}
S_n\coloneqq s_n(X^n)=\sum_{k=1}^n Z_k.
\label{eq:sum-score}
\end{equation}
Thus $s_n(x^n)$ in \eqref{eq:string-score} is the score of a specified
string, whereas $S_n$ in \eqref{eq:sum-score} is a random variable.
Probabilities and expectations involving $S_n$ are taken under $P^{\otimes n}$.
We will later compute the same score distribution in Schur eigenbases.
The justification is a short basis-independence calculation. For every two
density operators, let $E_x$ and $F_y$ be their spectral projectors for
distinct eigenvalues $x$ and $y$. If $\{\ket{e_\alpha}\}_\alpha$ and
$\{\ket{f_\beta}\}_\beta$ are orthonormal bases of their ranges, then
\begin{align}
\sum_{\alpha,\beta}x|\braket{e_\alpha}{f_\beta}|^2
&=x\Tr\!\left[
\left(\sum_\alpha\proj{e_\alpha}\right)
\left(\sum_\beta\proj{f_\beta}\right)\right]
\label{eq:score-projector-expand}\\
&=x\Tr[E_xF_y].
\label{eq:score-projector-invariance}
\end{align}
Every pair in this sum has score $\log (x/y)$ when $x,y>0$.
Thus the distribution of the score is unchanged by choices of bases
inside degenerate eigenspaces. The indexed distribution on individual
eigenvectors need not be unchanged. Applying
\eqref{eq:score-projector-invariance} to the tensor-power states permits
the change of eigenbases used in Section~\ref{subsec:averaging}.

The finite support of $Z$ gives a finite third absolute moment.
For $V(\rho\Vert\sigma)>0$, the Berry--Esseen theorem
\cite{Berry41,Esseen42} gives a constant $B>0$,
depending only on the fixed score distribution, such that
\begin{equation}
\sup_{x\in\mathbb R}\left|\Prob\{S_n\leq x\}
-\Phi\!\left(\frac{x-nD(\rho\Vert\sigma)}{\sqrt{nV(\rho\Vert\sigma)}}\right)\right|
\leq\frac B{\sqrt n}.
\label{eq:Berry-Esseen}
\end{equation}
Here the standard normal density and distribution function are
\begin{equation}
\phi(t)\coloneqq\frac{e^{-t^2/2}}{\sqrt{2\pi}},
\qquad
\Phi(t)\coloneqq\int_{-\infty}^t\phi(u)\,du.
\label{eq:normal-functions}
\end{equation}
Taking the limit of $\Prob\{S_n\leq x-h\}$ as $h\downarrow0$ and using
continuity of $\Phi$ gives the same bound for $\Prob\{S_n<x\}$.
This endpoint convention also covers atoms in the score distribution.

We need the probability that $S_n$ lies in an interval of fixed width.
For every real left endpoint $t$, subtract the upper and lower
Berry--Esseen estimates to obtain
\begin{align}
\Prob\{t\leq S_n<t+1\}
&=\Prob\{S_n<t+1\}-\Prob\{S_n<t\}
\label{eq:interval-subtraction}\\
&\leq
\Phi\!\left(\frac{t+1-nD(\rho\Vert\sigma)}{\sqrt{nV(\rho\Vert\sigma)}}\right)
-\Phi\!\left(\frac{t-nD(\rho\Vert\sigma)}{\sqrt{nV(\rho\Vert\sigma)}}\right)
+\frac{2B}{\sqrt n}
\label{eq:interval-two-errors}\\
&=\int_{(t-nD(\rho\Vert\sigma))/\sqrt{nV(\rho\Vert\sigma)}}^{(t+1-nD(\rho\Vert\sigma))/\sqrt{nV(\rho\Vert\sigma)}}\phi(u)\,du
+\frac{2B}{\sqrt n}
\label{eq:interval-normal-integral}\\
&\leq\frac{C_{\mathrm{int}}}{\sqrt n},
\qquad
C_{\mathrm{int}}\coloneqq2B+\frac1{\sqrt{2\pi V(\rho\Vert\sigma)}}.
\label{eq:interval-concentration}
\end{align}
The term $2B$ accounts for one approximation error at each endpoint.
The last line uses $\phi(u)\leq(2\pi)^{-1/2}$ and the standardized
interval length $1/\sqrt{nV(\rho\Vert\sigma)}$. Thus $C_{\mathrm{int}}$ is independent
of both $n$ and $t$. For a closed interval, use
$\Prob\{S_n\leq t+1\}-\Prob\{S_n<t\}$; the same bound applies.

The next estimate gives the classical type II error at a likelihood
threshold. For the classical hypotheses $P^{\otimes n}$ and
$Q^{\otimes n}$, define the acceptance set
\begin{equation}
\mathcal A_a\coloneqq
\{x^n\in\supp P^{\otimes n}:s_n(x^n)\geq a\},
\qquad a\in\mathbb R.
\label{eq:classical-acceptance-set}
\end{equation}
Strings with zero probability under $P^{\otimes n}$ are rejected. On $\mathcal A_a$,
the likelihood identity is
$Q^{\otimes n}(x^n)=P^{\otimes n}(x^n)2^{-s_n(x^n)}$.
Consequently,
\begin{align}
\beta_n^{\mathrm{cl}}(a)
&\coloneqq\sum_{x^n\in\mathcal A_a}Q^{\otimes n}(x^n)
\label{eq:classical-beta-definition}\\
&=\E_{P^{\otimes n}}\!\left[
2^{-S_n}\ind_{\{S_n\geq a\}}\right].
\label{eq:classical-beta-weighted}
\end{align}
To bound this expectation, partition the event $\{S_n\geq a\}$ into
the disjoint intervals $[a+k,a+k+1)$, for integers $k\geq0$:
\begin{align}
\E[2^{-S_n}\ind_{\{S_n\geq a\}}]
&=\sum_{k=0}^{\infty}
\E[2^{-S_n}\ind_{\{a+k\leq S_n<a+k+1\}}]
\label{eq:tail-partition-identity}\\
&\leq2^{-a}\sum_{k=0}^{\infty}2^{-k}
\Prob\{a+k\leq S_n<a+k+1\}
\label{eq:tail-partition}\\
&\leq\frac{C_{\mathrm{int}}2^{-a}}{\sqrt n}
\sum_{k=0}^{\infty}2^{-k}
\label{eq:tail-interval-bound}\\
&=\frac{2C_{\mathrm{int}}2^{-a}}{\sqrt n}.
\label{eq:weighted-tail}
\end{align}
The first equality exchanges nonnegative sums. On the $k$th interval,
$S_n\geq a+k$, so $2^{-S_n}\leq2^{-a-k}$, giving the next line.
The remaining steps use \eqref{eq:interval-concentration} with $t=a+k$
and the geometric sum $\sum_{k\geq0}2^{-k}=2$.

Each unit interval has probability at most of order $n^{-1/2}$, and
the likelihood weight decreases by a factor of two from one interval
to the next, giving us the prefactor in \eqref{eq:weighted-tail}.
For commuting states, a common-eigenbasis measurement realizes this
classical test, as recalled in Section~\ref{sec:achievability}. For
noncommuting states, the score distributions are analytic tools:
\eqref{eq:classical-beta-weighted} is not asserted to be the error of
the later quantum measurement. 
Instead,
\eqref{eq:weighted-tail} identifies the prefactor that the quantum
construction must achieve. Its negative logarithm contributes
$\tfrac12\log n$.

\subsection{Main theorem and the error estimate to be proved}\label{subsec:main-theorem}
The central limit estimate \eqref{eq:Berry-Esseen} identifies the
linear term $nD(\rho\Vert\sigma)$ and the square-root term
$\sqrt{nV(\rho\Vert\sigma)}\,\Phi^{-1}(\eps)$ in
\eqref{eq:intro-expansion}. The next theorem determines the logarithmic
term as well. The converse was proved by Cheng and Liu, namely the upper bound
on $\Dht^\eps$ in \eqref{eq:third-order-theorem}
\cite[Proposition~6.7]{CL26}. Our contribution is the matching
achievability lower bound, obtained by controlling the two measurement
probabilities separately.

\begin{standalonestatement}
\begin{theorem}[Third-order quantum hypothesis testing]\label{thm:third-order}
Let $\rho,\sigma$ be fixed finite-dimensional density operators with $\supp\rho\subseteq\supp\sigma$ and $V(\rho\Vert\sigma)>0$, where $D(\rho\Vert\sigma)$ and $V(\rho\Vert\sigma)$ are defined in \eqref{eq:relative-entropy} and \eqref{eq:relative-variance}. For every fixed $\eps\in(0,1)$,
\begin{equation}
\Dht^\eps(\rho^{\otimes n}\Vert\sigma^{\otimes n})
=nD(\rho\Vert\sigma)+\sqrt{nV(\rho\Vert\sigma)}\,\Phi^{-1}(\eps)+\frac12\log n+O(1).
\label{eq:third-order-theorem}
\end{equation}
The remainder is uniform for $\eps$ in every fixed compact subinterval of $(0,1)$.
\end{theorem}
\end{standalonestatement}

Theorem~\ref{thm:third-order} has two direct operational consequences.
Exponentiating its bounded remainder determines the optimal second error
probability up to constant factors. Inverting the expansion determines
the number of copies needed to meet both error constraints up to a
bounded additive term. We state both consequences before introducing
the measurement that attains the bound. The error-probability proof
is given here, and the sample-complexity proof is in
Appendix~\ref{app:sample-complexity}.

For a positive integer $n$, define
\begin{equation}
\beta_n^\star(\eps)
\coloneqq\beta_\eps(\rho^{\otimes n}\Vert\sigma^{\otimes n}),
\label{eq:optimal-beta-n}
\end{equation}
where the optimization is given in \eqref{eq:optimal-beta}.

\begin{corollary}[Optimal second error up to constant factors]
\label{cor:optimal-error-factors}
Under the hypotheses of Theorem~\ref{thm:third-order}, for every fixed
$\eps\in(0,1)$, there are constants
$0<\kappa_-\leq\kappa_+<\infty$, depending on $\rho,\sigma,\eps$ but
not on $n$, such that, for every positive integer $n$,
\begin{align}
\beta_n^\star(\eps)
&\geq\frac{\kappa_-}{\sqrt n}\,
2^{-nD(\rho\Vert\sigma)-\sqrt{nV(\rho\Vert\sigma)}\,\Phi^{-1}(\eps)},
\label{eq:optimal-beta-factors}\\
\beta_n^\star(\eps)
&\leq\frac{\kappa_+}{\sqrt n}\,
2^{-nD(\rho\Vert\sigma)-\sqrt{nV(\rho\Vert\sigma)}\,\Phi^{-1}(\eps)}.
\label{eq:optimal-beta-factors-upper}
\end{align}
The constants can be chosen uniformly for $\eps$ in each fixed compact
subinterval of $(0,1)$.
\end{corollary}

\begin{proof}
Exponentiating \eqref{eq:third-order-theorem} gives
\eqref{eq:optimal-beta-factors}--\eqref{eq:optimal-beta-factors-upper}
for all sufficiently large $n$.
To cover the remaining finitely many integers, recall that we have
restricted to $\supp\sigma$, so $\sigma>0$. If
$\lambda_{\min}(\sigma)>0$ is its smallest eigenvalue, then
$\sigma^{\otimes n}\geq\lambda_{\min}(\sigma)^n\rho^{\otimes n}$,
because $\rho^{\otimes n}\leq I$. Every feasible effect in
\eqref{eq:optimal-beta} therefore satisfies
\begin{equation}
\Tr[T\sigma^{\otimes n}]
\geq\lambda_{\min}(\sigma)^n\Tr[T\rho^{\otimes n}]
\geq(1-\eps)\lambda_{\min}(\sigma)^n>0.
\label{eq:finite-copy-beta-positive}
\end{equation}
Thus $\kappa_-$ can be decreased and $\kappa_+$ increased to cover
those integers. The same argument is uniform on each compact error
interval: the remainder in Theorem~\ref{thm:third-order} is uniform
there, $1-\eps$ is bounded away from zero, and
$\Phi^{-1}(\eps)$ is bounded.
\end{proof}

The complementary question prescribes both error probabilities and
asks for the fewest copies. Following the asymmetric sample-complexity
formulation of \cite{SampleComplexity25}, define, for
$\eps,\delta\in(0,1)$,
\begin{equation}
n_\star(\eps,\delta)
\coloneqq\min\big\{n\in\mathbb N:
\beta_n^\star(\eps)\leq\delta\big\},
\label{eq:sample-complexity-definition}
\end{equation}
where $\mathbb N$ denotes the positive integers and the states are fixed.
The next corollary refines the asymmetric bounds in
\cite{SampleComplexity25} by resolving both corrections beyond the
leading relative-entropy term.

\begin{corollary}[Number of copies up to a bounded additive term]
\label{cor:sample-complexity}
Under the hypotheses of Theorem~\ref{thm:third-order}, for every fixed
$\eps\in(0,1)$, as $\delta\downarrow0$,
\begin{equation}
\begin{aligned}
n_\star(\eps,\delta)
=\frac{\log(1/\delta)}{D(\rho\Vert\sigma)}
-\frac{\sqrt{V(\rho\Vert\sigma)}\,\Phi^{-1}(\eps)}
       {D(\rho\Vert\sigma)^{3/2}}
  \sqrt{\log(1/\delta)}
-\frac{\log \bigl(\log(1/\delta)\bigr)}
        {2D(\rho\Vert\sigma)}+O(1).
\end{aligned}
\label{eq:sample-complexity-expansion}
\end{equation}
The remainder can depend on $\rho,\sigma,\eps$ but is bounded
independently of $\delta$.
\end{corollary}

The proof of Corollary~\ref{cor:sample-complexity} is given in
Appendix~\ref{app:sample-complexity}. It inverts the three explicit
terms in \eqref{eq:third-order-theorem} and shows that 
rounding changes the sample complexity only by a constant factor.

The next proposition gives an implicit description of the measurement.

\begin{proposition}[Separate error estimates]\label{prop:central-errors}
Let $\rho,\sigma$ be fixed finite-dimensional density operators with $\supp\rho\subseteq\supp\sigma$ and $V(\rho\Vert\sigma)>0$, and let $S_n$ be the independent score sum defined in \eqref{eq:sum-score}. There is a constant $C_{\mathrm{test}}>0$, depending only on the state pair and dimension and independent of $n,a$, such that, for every integer $n\geq1$ and real threshold $a$, there exists a binary measurement effect $0\leq T_{n,a}\leq I$ on the original $n$ systems such that
\begin{align}
\Tr[(I-T_{n,a})\rho^{\otimes n}]&\leq\Prob\{S_n<a\}+\frac{C_{\mathrm{test}}}{\sqrt n},\label{eq:central-alpha}\\
\Tr[T_{n,a}\sigma^{\otimes n}]&\leq\frac{C_{\mathrm{test}}2^{-a}}{\sqrt n}.
\label{eq:central-beta}
\end{align}
\end{proposition}

In the commuting case, one can take
$C_{\mathrm{test}}=2C_{\mathrm{int}}$, with $C_{\mathrm{int}}$ given in
\eqref{eq:interval-concentration}. In the noncommuting case,
$C_{\mathrm{test}}=C_{\mathrm{av}}$ as in \eqref{eq:average-residual-3},
and the explicit value of $C_{\mathrm{av}}$ is given in
\eqref{eq:average-overlap-final}.
The constant $C_{\mathrm{test}}$ need not remain bounded as the dimension grows, an eigenvalue gap closes, or $V(\rho\Vert\sigma)$ tends to zero. Proposition~\ref{prop:central-errors} is the new achievability estimate. Theorem~\ref{thm:third-order} follows by shifting $a$ downward by a sufficiently large constant in \eqref{eq:Berry-Esseen}, and by the known converse \cite[Proposition~6.7]{CL26}, whose proof is included in Appendix~\ref{app:converse}.

The theorem asserts a bounded remainder and does not assert that this remainder converges. The zero-variance case has different behavior; see \cite[Section~5]{Li14}.

For noncommuting states, the measurement attaining
Proposition~\ref{prop:central-errors} uses the Helstrom--Holevo test
\cite{Helstrom1969Detection,Holevo1973Decision} on a retained subspace
of each Schur block. We apply the Schur transform $U_n$, measure the
Young-diagram label $\lambda$, and perform the binary measurement
with acceptance projector $\Theta_{\lambda,a}$ in
\eqref{eq:physical-effect}; see Section~\ref{subsec:physical-test}
and Figure~\ref{fig:measurement-circuit}. The projector
$\Theta_{\lambda,a}$ minimizes the weighted error for the compressed
pair $(C_{\lambda,a},B_{\lambda,a})$ in
\eqref{eq:block-compressed-pair}. This restricted optimality, together
with the separate estimate for the discarded subspace, gives the
achievable error bounds. Note that the full effect $T_{n,a}$ in
\eqref{eq:full-test} is not asserted to be the optimal test
for $\rho^{\otimes n}$ and $\sigma^{\otimes n}$.
Efficient implementations of the Schur transform are available
\cite{BCH06,BCH07,CMT24}; the state-dependent binary measurement
$\{\Theta_{\lambda,a},I-\Theta_{\lambda,a}\}$ requires a separate
implementation analysis at the precision needed for~\eqref{eq:central-beta}.

\section{Achievability in general dimension}\label{sec:achievability}
We prove Proposition~\ref{prop:central-errors} by constructing a binary
measurement and bounding its two error probabilities. Commuting states
reduce to a classical likelihood-ratio test. For noncommuting states,
permutation symmetry gives a common decomposition into orthogonal
subspaces. We state this decomposition, define a test on each block,
and combine the error bounds.

We first recall the classical likelihood-ratio argument underlying
Strassen's refined testing analysis \cite[Theorem~3.1]{Strassen}.
If $\rho$ and $\sigma$ commute, choose a common orthonormal eigenbasis
$\{\ket{e_j}\}_j$, with eigenvalues $p_j$ and $q_j$, respectively.
Measuring each copy in this basis gives a string
$j^n\coloneqq(j_1,\ldots,j_n)$ with probabilities
\begin{equation}
p(j^n)\coloneqq\prod_{s=1}^n p_{j_s},
\qquad
q(j^n)\coloneqq\prod_{s=1}^n q_{j_s}.
\label{eq:commuting-string-probabilities}
\end{equation}
In this common eigenbasis, the only pairs with positive
Nussbaum--Szko{\l}a probability are $(j,j)$ with $p_j>0$; we identify
each such pair with its single index $j$.
Reject strings with $p(j^n)=0$. For each remaining string, the score function \eqref{eq:string-score}
specializes to $s_n(j^n)\coloneqq\log[p(j^n)/q(j^n)]$. Accept $\rho$ exactly when
$s_n(j^n)\geq a$. In this common eigenbasis, the
Nussbaum--Szko{\l}a score \eqref{eq:NS-score} is the classical log
likelihood score, so its sum evaluated on the observed string is $s_n(j^n)$.

The probability of rejecting $\rho$ when it was prepared is $\Prob\{S_n<a\}$. On accepted
strings, $q(j^n)=p(j^n)2^{-s_n(j^n)}$, and hence
\begin{align}
\alpha(T_{n,a})&=\Prob\{S_n<a\},
\label{eq:commuting-alpha}\\
\beta(T_{n,a})
&=\sum_{\substack{j^n:p(j^n)>0\\s_n(j^n)\geq a}}
q(j^n)
=\E[2^{-S_n}\ind_{\{S_n\geq a\}}]
\label{eq:commuting-beta-identity}\\
&\leq\frac{2C_{\mathrm{int}}2^{-a}}{\sqrt n},
\label{eq:commuting-beta-bound}
\end{align}
where the last line follows from \eqref{eq:weighted-tail}.
This proves Proposition~\ref{prop:central-errors} in the commuting case.

We therefore assume $[\rho,\sigma]\ne0$ below. As in
Section~\ref{subsec:definitions}, work on $\supp\sigma$, whose
dimension is $d$. Order the eigenvalues of $\rho$ as
$p_1\geq\cdots\geq p_d\geq0$, including any zeros.
The blocklength $n$ is fixed during the measurement construction.
We suppress this dependence in block operators while displaying their
dependence on the variable threshold $a$.

\subsection{Common blocks and their probabilities}\label{subsec:block-reduction}
Both tensor-power states $\rho^{\otimes n}$ and $\sigma^{\otimes n}$
are unchanged by permutations of their $n$
factors. Schur--Weyl duality expresses this shared symmetry as a common
block decomposition. Its labels are partitions of $n$ with at most
$d$ parts, written as the set
\begin{equation}
\Lambda_n\coloneqq
\left\{\lambda\in\mathbb Z_{\geq0}^d:
\lambda_1\geq\cdots\geq\lambda_d,\ \sum_{j=1}^d\lambda_j=n\right\}.
\label{eq:schur-label-set}
\end{equation}
In the standard unitary form of Schur--Weyl duality
\cite[Theorem~5.18.4 and Corollary~5.19.2]{Etingof11}, the same unitary
$U_n$ gives, for every matrix $X$ on $\mathbb C^d$,
\begin{equation}
U_nX^{\otimes n}U_n^\dagger
=\bigoplus_{\lambda\in\Lambda_n}\Gamma_\lambda(X)\otimes I_{m_\lambda}.
\label{eq:Schur-decomposition}
\end{equation}
The set $\Lambda_n$ in \eqref{eq:schur-label-set} indexes the nonzero
representation spaces $\mathcal U_\lambda$ appearing in the
decomposition \cite[Theorem~5.22.1]{Etingof11}. The positive integer
$m_\lambda$ counts identical copies of the corresponding block. The identity $I_{m_\lambda}$ acts on the multiplicity space.
For one-copy unitaries $R$, the action $\Gamma_\lambda(R)$ on
$\mathcal U_\lambda$ is irreducible: it has no nonzero proper invariant
subspace.
The map $\Gamma_\lambda$ preserves products and adjoints, and its entries
are homogeneous polynomials of degree $n$ in those of $X$.
These properties follow by restricting $X^{\otimes n}$ to a fixed
representation copy in \eqref{eq:Schur-decomposition}. The decomposition
for invertible $X$ extends to singular $X$ by continuity.
In particular, $\Gamma_\lambda$ preserves positivity.

Write the unnormalized block operators as
\begin{equation}
\rho_\lambda\coloneqq\Gamma_\lambda(\rho),\qquad
\sigma_\lambda\coloneqq\Gamma_\lambda(\sigma).
\label{eq:block-operators}
\end{equation}
They need not have trace one. Measuring $\lambda$ leaves either
tensor-power state unchanged before conditioning on the outcome.
When $\rho^{\otimes n}$ is prepared, its probability is
$m_\lambda\Tr[\rho_\lambda]$; conditional on a positive-probability
label, the representation state is $\rho_\lambda/\Tr[\rho_\lambda]$
and the multiplicity state is $I_{m_\lambda}/m_\lambda$.
The state $\sigma^{\otimes n}$ has the same conditional multiplicity state, so this
register carries no further information once the label is known.

The largest eigenvalue of $\rho_\lambda$ will set the spectral cutoff for $\sigma_\lambda$.
Define
\begin{equation}
P_\lambda\coloneqq\norm{\rho_\lambda},\qquad
0\leq\rho_\lambda\leq P_\lambda I,\qquad
\sum_{\lambda\in\Lambda_n}m_\lambda\Tr[\rho_\lambda]=1.
\label{eq:block-top}
\end{equation}
We will retain $P_\lambda$ in this operator form; no formula for it in
terms of the label is needed. The last identity is the normalization
that will allow the block estimates to be averaged directly in the
product state $\rho^{\otimes n}$.

\subsection{The measurement and its weighted error}\label{subsec:physical-test}
Fix an arbitrary real threshold $a$. The classical likelihood comparison
accepts $\rho$ when its eigenvalue $x$ satisfies $x\geq2^a y$, where $y$ is the corresponding eigenvalue of $\sigma$. Within a quantum block, the two eigenbases need
not agree. We first retain eigenvalues of $\sigma_\lambda$ small enough to compare with the largest eigenvalue $P_\lambda$ of $\rho_\lambda$:
\begin{equation}
\Pi_{\lambda,a}\coloneqq
\ind_{\{\sigma_\lambda\leq P_\lambda2^{-a}I\}}.
\label{eq:block-cutoff}
\end{equation}
The projection $\Pi_{\lambda,a}$ in \eqref{eq:block-cutoff} is the
first departure from the classical test. In a common eigenbasis, the
comparison $x\geq2^a y$ specifies an acceptance set directly. For
noncommuting states, pairs of eigenvectors of $\rho_\lambda$ and
$\sigma_\lambda$ do not label a single orthogonal measurement, so we
cannot implement that scalar comparison in the same way. The cutoff
$\Pi_{\lambda,a}$ is a spectral projector of $\sigma_\lambda$ and
therefore defines a physical subspace. The compressed null operator
$\Pi_{\lambda,a}\rho_\lambda\Pi_{\lambda,a}$ and the scaled alternative
$2^a\Pi_{\lambda,a}\sigma_\lambda\Pi_{\lambda,a}$ are both bounded by
$P_\lambda I$. This common bound allows us to control their overlap
uniformly in the threshold $a$.
An eigenvalue of $\sigma_\lambda$ rejected by this cutoff exceeds
$P_\lambda2^{-a}$. Since every eigenvalue of $\rho_\lambda$ is at most $P_\lambda$, the rejected weight of $\rho_\lambda$ can be bounded by the classical score event
$\{S_n<a\}$; Section~\ref{subsec:averaging} gives the calculation.

On the retained subspace, define
\begin{equation}
C_{\lambda,a}\coloneqq\Pi_{\lambda,a}\rho_\lambda\Pi_{\lambda,a},
\qquad
B_{\lambda,a}\coloneqq
2^a\Pi_{\lambda,a}\sigma_\lambda\Pi_{\lambda,a}.
\label{eq:block-compressed-pair}
\end{equation}
Compression keeps the matrix elements between retained vectors.
The trace of $C_{\lambda,a}$ is the weight of $\rho_\lambda$ that survives the cutoff,
so it should not be renormalized. Both operators in
\eqref{eq:block-compressed-pair} are positive semidefinite and at most
$P_\lambda I$ on this subspace. They need not commute.
The factor $2^a$ gives the second error the same likelihood weight
as in the classical comparison.

\begin{figure}[!t]
\centering
\includegraphics[width=\textwidth]{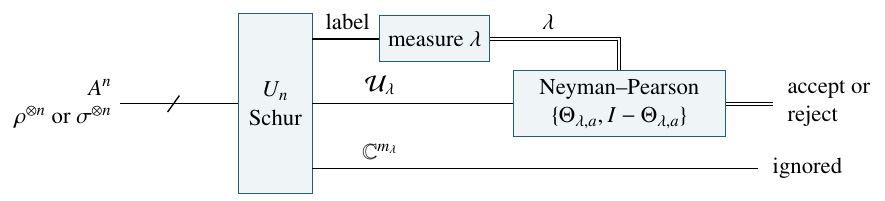}
\caption{The measurement on $n$ copies at threshold $a$. Single lines denote quantum registers and double lines denote classical information. The measured label $\lambda$ selects the binary Neyman--Pearson test $\Theta_{\lambda,a}$ defined in \eqref{eq:physical-effect}; the multiplicity register is untouched. The construction is exact and does not assert an efficient implementation of the block measurement.}
\label{fig:measurement-circuit}
\end{figure}

Use the ordinary Neyman--Pearson test for this compressed pair:
\begin{equation}
\Theta_{\lambda,a}\coloneqq
\ind_{\{C_{\lambda,a}-B_{\lambda,a}\geq0\}}
\quad\text{on }\operatorname{ran}\Pi_{\lambda,a},
\qquad
\Theta_{\lambda,a}=0\quad\text{on }\ker\Pi_{\lambda,a}.
\label{eq:physical-effect}
\end{equation}
Thus $\Theta_{\lambda,a}$ is a projector with
$0\leq\Theta_{\lambda,a}\leq\Pi_{\lambda,a}$. The stated convention
excludes the zero eigenspace outside the retained subspace.
For $P_\lambda=0$, positive definiteness of $\sigma_\lambda$ gives
$\Pi_{\lambda,a}=\Theta_{\lambda,a}=0$, so labels with $\rho_\lambda=0$ are rejected. The full effect on the $n$ input systems is
\begin{equation}
T_{n,a}\coloneqq U_n^\dagger
\left[\bigoplus_{\lambda\in\Lambda_n}
\Theta_{\lambda,a}\otimes I_{m_\lambda}\right]U_n.
\label{eq:full-test}
\end{equation}
Figure~\ref{fig:measurement-circuit} implements this effect directly:
apply $U_n$, read the label $\lambda$, and perform the binary measurement
$\{\Theta_{\lambda,a},I-\Theta_{\lambda,a}\}$ on the representation
register. The multiplicity register is untouched. No inverse transform
is needed; $U_n^\dagger$ in \eqref{eq:full-test} expresses the effect
in input coordinates. The cutoff is part of the definition of
$\Theta_{\lambda,a}$ and need not be measured separately.

The weighted error within the retained subspace is
\begin{equation}
f_{\lambda,a}\coloneqq
\Tr[(\Pi_{\lambda,a}-\Theta_{\lambda,a})\rho_\lambda]
+2^a\Tr[\Theta_{\lambda,a}\sigma_\lambda].
\label{eq:block-weighted-error}
\end{equation}
This has the usual form of a weighted sum of the two testing errors.
The first term counts the rejected weight of $\rho_\lambda$ within the retained subspace; the weight rejected by $I-\Pi_{\lambda,a}$ is accounted for separately. To express \eqref{eq:block-weighted-error} in the
compressed operators, use
$\Pi_{\lambda,a}\Theta_{\lambda,a}
=\Theta_{\lambda,a}\Pi_{\lambda,a}=\Theta_{\lambda,a}$ and trace cyclicity:
\begin{align}
\Tr[(\Pi_{\lambda,a}-\Theta_{\lambda,a})C_{\lambda,a}]
&=\Tr[\Pi_{\lambda,a}(\Pi_{\lambda,a}-\Theta_{\lambda,a})
\Pi_{\lambda,a}\rho_\lambda]
\label{eq:compression-alpha-cycle}\\
&=\Tr[(\Pi_{\lambda,a}-\Theta_{\lambda,a})\rho_\lambda],
\label{eq:compression-alpha-identity}\\
\Tr[\Theta_{\lambda,a}B_{\lambda,a}]
&=2^a\Tr[\Pi_{\lambda,a}\Theta_{\lambda,a}
\Pi_{\lambda,a}\sigma_\lambda]
=2^a\Tr[\Theta_{\lambda,a}\sigma_\lambda].
\label{eq:compression-beta-identity}
\end{align}
No commutation between $\rho_\lambda$ and the cutoff is used.

For every effect $0\leq T\leq\Pi_{\lambda,a}$, the compressed weighted error is
\begin{equation}
\Tr[(\Pi_{\lambda,a}-T)C_{\lambda,a}]
+\Tr[TB_{\lambda,a}]
=\Tr[C_{\lambda,a}]
-\Tr[T(C_{\lambda,a}-B_{\lambda,a})].
\label{eq:NP-variational}
\end{equation}
The Neyman--Pearson test \eqref{eq:physical-effect} accepts on the
positive eigenspaces of $C_{\lambda,a}-B_{\lambda,a}$ and therefore
minimizes \eqref{eq:NP-variational}. Applying the Helstrom--Holevo
formula (see, e.g., \cite[Theorem~5.3]{KLW26}) and the inequality of Audenaert
et al.\ \cite[Theorem~1]{ACM07} to the positive semidefinite pair
$C_{\lambda,a},B_{\lambda,a}$ gives
\begin{align}
f_{\lambda,a}
&=\frac{\Tr[C_{\lambda,a}+B_{\lambda,a}]
-\norm{C_{\lambda,a}-B_{\lambda,a}}_1}{2}
\label{eq:Helstrom-compressed}\\
&\leq\Tr[C_{\lambda,a}^{1/2}B_{\lambda,a}^{1/2}].
\label{eq:standard-overlap-bound}
\end{align}
The last step applies the Audenaert et al.\ trace inequality with
$A=C_{\lambda,a}$, $B=B_{\lambda,a}$, and exponent $s=1/2$
(see, e.g., \cite[Lemma~5.5]{KLW26}).
The inequality allows arbitrary positive semidefinite operators;
trace-one normalization and invertibility are not required.
Thus the square roots enter the error estimate, while the measurement
itself is the ordinary test \eqref{eq:physical-effect}.

The measurement errors depend on the sum of these overlaps, with
the Schur multiplicity factors $m_\lambda$. We therefore bound that
sum directly. The next lemma is the main new estimate; its proof in
Sections~\ref{subsec:large-small}--\ref{subsec:trace-comparison} uses
one product-state variance and two trace comparisons.

\Needspace{11\baselineskip}
\begin{lemma}[Averaged overlap estimate]\label{prop:compressed-test}
Let $\rho,\sigma$ be fixed density operators on $\mathbb C^d$, with
$\sigma>0$ and $[\rho,\sigma]\ne0$. For each integer $n\geq1$, let
$\rho_\lambda,\sigma_\lambda$ and $m_\lambda$ be their Schur operators
and multiplicities in \eqref{eq:Schur-decomposition}--\eqref{eq:block-operators}.
Set $P_\lambda\coloneqq\norm{\rho_\lambda}$ and, for every real $a$, define
$\Pi_{\lambda,a}$, $C_{\lambda,a}$, and $B_{\lambda,a}$ by
\eqref{eq:block-cutoff}--\eqref{eq:block-compressed-pair}.
There is a constant $C_{\mathrm{av}}>0$, depending only on the fixed
states and dimension, such that
\begin{equation}
\sum_{\lambda\in\Lambda_n}m_\lambda
\Tr[C_{\lambda,a}^{1/2}B_{\lambda,a}^{1/2}]
\leq\frac{C_{\mathrm{av}}}{\sqrt n}
\qquad\forall\,n\geq1,\ a\in\mathbb R.
\label{eq:averaged-overlap}
\end{equation}
The sum includes blocks with $\rho_\lambda=0$, whose compressed operators are zero.
The constant is independent of $n$ and $a$.
\end{lemma}

\paragraph{Why the bound is $n^{-1/2}$ and uniform in $a$.}
The inverse-square-root scale comes from fluctuations in the product
state. Section~\ref{subsec:compressed-estimate} chooses a one-copy
operator $X$ with positive expectation $\mu=\Tr[\rho X]$ in $\rho$
and collective mean $n\mu$ in $\rho^{\otimes n}$; see
\eqref{eq:block-active-transition} and
\eqref{eq:collective-transition-mean}. Its centered second moment is
of order $n$, because expectations of centered terms on distinct
copies factor and vanish. The polar estimate
\eqref{eq:block-polar-trace-variance} contributes $1/(n\mu)$.
The two trace comparisons in Lemma~\ref{lem:null-trace-comparisons}
then convert product-state moments into the required square-root
traces with constants independent of $n$ and the Schur label.
Weighted Cauchy--Schwarz in \eqref{eq:average-CS} gives
$n^{-1}\sqrt{O(n)O(1)}=O(n^{-1/2})$.

Uniformity in $a$ follows from the fixed spectral shift in
Lemma~\ref{lem:cutoff-shift}. The same contraction in each block
works for every cutoff, and the factor $2^a$ in
$B_{\lambda,a}$ compensates for the cutoff $P_\lambda2^{-a}$ in
\eqref{eq:block-cutoff}. The resulting interval weights have the
same geometric sum for every $a$. The exact substitution in
\eqref{eq:cutoff-block-substitution}--\eqref{eq:block-shift-overlap}
therefore bounds each overlap by a trace-norm change independent of
$a$. 

Combining \eqref{eq:standard-overlap-bound} with the lemma gives
\begin{equation}
\sum_\lambda m_\lambda f_{\lambda,a}
\leq\sum_\lambda m_\lambda
\Tr[C_{\lambda,a}^{1/2}B_{\lambda,a}^{1/2}]
\leq\frac{C_{\mathrm{av}}}{\sqrt n}.
\label{eq:averaged-residual-bound}
\end{equation}
The two terms defining $f_{\lambda,a}$ in
\eqref{eq:block-weighted-error} are nonnegative. Thus this single
averaged bound controls both the additional probability of rejecting $\rho^{\otimes n}$ when it was prepared and $2^a$ times the probability of accepting it when $\sigma^{\otimes n}$ was prepared.
Noncommutation is used to construct the spectral shift in the proof;
the classical test \eqref{eq:commuting-alpha}--\eqref{eq:commuting-beta-bound}
already covers commuting states.

\subsection{The two errors and the threshold choice}\label{subsec:averaging}
The cutoff \eqref{eq:block-cutoff} rejects some weight of $\rho^{\otimes n}$,
which we will bound by $\Prob\{S_n<a\}$. The weighted error
$f_{\lambda,a}$ in \eqref{eq:block-weighted-error} controls the two
errors within the retained subspace. This separation keeps the
classical threshold probability's coefficient equal to one.

Using $\Theta_{\lambda,a}\leq\Pi_{\lambda,a}$ and
\eqref{eq:block-weighted-error}, we obtain
\begin{align}
\Tr[(I-\Theta_{\lambda,a})\rho_\lambda]
&=\Tr[(I-\Pi_{\lambda,a})\rho_\lambda]
+\Tr[(\Pi_{\lambda,a}-\Theta_{\lambda,a})\rho_\lambda]
\label{eq:physical-alpha-start}\\
&\leq\Tr[(I-\Pi_{\lambda,a})\rho_\lambda]+f_{\lambda,a},
\label{eq:physical-alpha-end}\\
2^a\Tr[\Theta_{\lambda,a}\sigma_\lambda]
&\leq f_{\lambda,a}.
\label{eq:physical-beta-end}
\end{align}
The inequalities use nonnegativity of the two terms defining
$f_{\lambda,a}$. We now estimate the first term in
\eqref{eq:physical-alpha-end}. Choose complete orthonormal block eigenbases:
\begin{equation}
\rho_\lambda=\sum_i x_{\lambda i}\proj{u_{\lambda i}},
\qquad
\sigma_\lambda=\sum_j y_{\lambda j}\proj{v_{\lambda j}}.
\label{eq:block-eigenbases}
\end{equation}
Here $0\leq x_{\lambda i}\leq P_\lambda$ and $y_{\lambda j}>0$.
The cutoff is diagonal in the second basis, so
\begin{equation}
I-\Pi_{\lambda,a}
=\sum_j\ind_{\{y_{\lambda j}>P_\lambda2^{-a}\}}
\proj{v_{\lambda j}}.
\label{eq:cutoff-complement}
\end{equation}
Substitution into the trace and then expansion of $\rho_\lambda$ give
\begin{align}
\Tr[(I-\Pi_{\lambda,a})\rho_\lambda]
&=\sum_j\ind_{\{y_{\lambda j}>P_\lambda2^{-a}\}}
\bra{v_{\lambda j}}\rho_\lambda\ket{v_{\lambda j}}
\label{eq:cutoff-trace-matrix-element}\\
&=\sum_{i,j}x_{\lambda i}|\braket{u_{\lambda i}}{v_{\lambda j}}|^2
\ind_{\{y_{\lambda j}>P_\lambda2^{-a}\}}.
\label{eq:cutoff-trace-expansion}
\end{align}
The squared overlap is the probability of outcome $j$ when measuring the $\sigma_\lambda$ eigenbasis on the eigenvector $\ket{u_{\lambda i}}$ of $\rho_\lambda$.
For every term with $x_{\lambda i}>0$ rejected by the cutoff,
\begin{equation}
y_{\lambda j}>P_\lambda2^{-a},
\quad x_{\lambda i}\leq P_\lambda
\quad\Longrightarrow\quad
\frac{x_{\lambda i}}{y_{\lambda j}}<2^a
\quad\Longrightarrow\quad
\log (x_{\lambda i}/y_{\lambda j})<a.
\label{eq:rejected-score}
\end{equation}
Terms with $x_{\lambda i}=0$ vanish and are omitted before taking
logarithms. All other summands are nonnegative, so enlarging the
indicator event in \eqref{eq:cutoff-trace-expansion} yields
\begin{equation}
\sum_\lambda m_\lambda\Tr[(I-\Pi_{\lambda,a})\rho_\lambda]
\leq\sum_{\lambda,i:x_{\lambda i}>0,j}
m_\lambda x_{\lambda i}|\braket{u_{\lambda i}}{v_{\lambda j}}|^2
\ind_{\{\log (x_{\lambda i}/y_{\lambda j})<a\}}.
\label{eq:NS-cutoff-paired-sum}
\end{equation}

To identify this sum, first choose the same multiplicity basis
$\{\ket t\}_{t=1}^{m_\lambda}$ for both hypotheses. Full eigenvectors
of the two tensor-power states are
\begin{equation}
\ket{\widehat u_{\lambda i t}}\coloneqq
U_n^\dagger(\ket{u_{\lambda i}}\otimes\ket t),
\qquad
\ket{\widehat v_{\lambda j t}}\coloneqq
U_n^\dagger(\ket{v_{\lambda j}}\otimes\ket t),
\label{eq:full-Schur-eigenvectors}
\end{equation}
where each tensor product is placed in its $\lambda$ summand.
Their eigenvalues are $x_{\lambda i}$ and $y_{\lambda j}$.
Orthogonality of the summands and the multiplicity basis gives
\begin{equation}
|\braket{\widehat u_{\lambda i t}}{\widehat v_{\mu j s}}|^2
=\delta_{\lambda\mu}\delta_{ts}
|\braket{u_{\lambda i}}{v_{\lambda j}}|^2.
\label{eq:Schur-paired-overlaps}
\end{equation}
Summing the corresponding Nussbaum--Szko{\l}a weights over $t,s$
produces the factor $m_\lambda$ in \eqref{eq:NS-cutoff-paired-sum}.
Thus its right side is the score probability for the full state pair.

By the spectral-projector identity \eqref{eq:score-projector-invariance},
we may compute this score probability in tensor-product eigenbases
instead. For strings $i^n\coloneqq(i_1,\ldots,i_n)$ and
$j^n\coloneqq(j_1,\ldots,j_n)$, set
$x^n\coloneqq((i_1,j_1),\ldots,(i_n,j_n))$. We omit strings with zero
probability under $P^{\otimes n}$, since they contribute no weight.
For every remaining $x^n\in(\supp P)^n$, the weights and scores become
\begin{align}
\left(\prod_{s=1}^n p_{i_s}\right)
\left|\left(\bigotimes_{s=1}^n\bra{u_{i_s}}\right)
\left(\bigotimes_{s=1}^n\ket{v_{j_s}}\right)\right|^2
&=\prod_{s=1}^n p_{i_s}|\braket{u_{i_s}}{v_{j_s}}|^2
=\prod_{s=1}^nP(i_s,j_s),
\label{eq:product-paired-weights}\\
\log \frac{\prod_{s=1}^n p_{i_s}}{\prod_{s=1}^n q_{j_s}}
&=\sum_{s=1}^n\log \frac{p_{i_s}}{q_{j_s}}
=s_n(x^n).
\label{eq:product-paired-score}
\end{align}
The factors in the first line are independent one-copy probabilities.
The second line is the deterministic score \eqref{eq:string-score}.
Under these product probabilities, its value is the random sum $S_n$
in \eqref{eq:sum-score}. We have therefore proved
\begin{equation}
\sum_{\lambda,i:x_{\lambda i}>0,j}
m_\lambda x_{\lambda i}|\braket{u_{\lambda i}}{v_{\lambda j}}|^2
\ind_{\{\log (x_{\lambda i}/y_{\lambda j})<a\}}
=\Prob\{S_n<a\}.
\label{eq:NS-cutoff-comparison}
\end{equation}
This change of eigenbases computes a scalar distribution used in the
proof; it does not add a measurement to \eqref{eq:full-test}.

The remaining errors are controlled directly by
\eqref{eq:averaged-residual-bound}. In the noncommuting case, set
\begin{equation}
C_{\mathrm{test}}\coloneqq C_{\mathrm{av}},\qquad
\sum_\lambda m_\lambda f_{\lambda,a}
\leq\frac{C_{\mathrm{test}}}{\sqrt n}.
\label{eq:average-residual-3}
\end{equation}
Combining \eqref{eq:physical-alpha-end}--\eqref{eq:physical-beta-end}
with \eqref{eq:NS-cutoff-paired-sum}--\eqref{eq:NS-cutoff-comparison}
and this average proves
\begin{equation}
\alpha(T_{n,a})\leq\Prob\{S_n<a\}+\frac{C_{\mathrm{test}}}{\sqrt n},
\qquad
\beta(T_{n,a})\leq\frac{C_{\mathrm{test}}2^{-a}}{\sqrt n}.
\label{eq:full-test-errors}
\end{equation}
These are the bounds in Proposition~\ref{prop:central-errors}.
For the commuting case, take $C_{\mathrm{test}}\geq2C_{\mathrm{int}}$
as permitted by \eqref{eq:commuting-beta-bound}.

It remains to choose $a$ so that the first error probability is at
most $\eps$. Put $z_\eps\coloneqq\Phi^{-1}(\eps)$ and choose
\begin{equation}
a_n\coloneqq nD(\rho\Vert\sigma)+\sqrt{nV(\rho\Vert\sigma)}\,z_\eps-c_-,
\label{eq:achievable-threshold}
\end{equation}
where the positive constant $c_-$ will absorb the approximation errors.
The Berry--Esseen theorem and \eqref{eq:full-test-errors} give
\begin{equation}
\alpha(T_{n,a_n})\leq
\Phi\!\left(z_\eps-\frac{c_-}{\sqrt{nV(\rho\Vert\sigma)}}\right)
+\frac{B+C_{\mathrm{test}}}{\sqrt n}.
\label{eq:threshold-calibration-1}
\end{equation}
Recall the density $\phi$ from \eqref{eq:normal-functions}, and define
\begin{equation}
m_\eps\coloneqq\min_{t\in[z_\eps-1,z_\eps]}\phi(t)>0,
\qquad
h_n\coloneqq\frac{c_-}{\sqrt{nV(\rho\Vert\sigma)}}.
\label{eq:normal-local-lower-bound}
\end{equation}
The minimum is positive by continuity and strict positivity on this
fixed compact interval. For sufficiently large $n$, $h_n\leq1$, so
\begin{align}
\eps-\Phi(z_\eps-h_n)
&=\int_{z_\eps-h_n}^{z_\eps}\phi(t)\,dt
\label{eq:normal-threshold-integral}\\
&\geq m_\eps h_n
=\frac{m_\eps c_-}{\sqrt{nV(\rho\Vert\sigma)}}.
\label{eq:normal-threshold-decrease}
\end{align}
Substitution into \eqref{eq:threshold-calibration-1} yields
\begin{equation}
\alpha(T_{n,a_n})\leq
\eps+\frac{B+C_{\mathrm{test}}-m_\eps c_-/\sqrt{V(\rho\Vert\sigma)}}{\sqrt n}.
\label{eq:threshold-feasibility}
\end{equation}
Thus the fixed choice
$c_-\geq(B+C_{\mathrm{test}})\sqrt{V(\rho\Vert\sigma)}/m_\eps$
ensures $\alpha(T_{n,a_n})\leq\eps$ for all sufficiently large $n$.
Lowering the threshold by a constant creates probability slack of
order $n^{-1/2}$, which absorbs the two errors of that same order.

This feasible test bounds the optimal type II error:
\begin{equation}
\beta_\eps(\rho^{\otimes n}\Vert\sigma^{\otimes n})
\leq\beta(T_{n,a_n})
\leq C_{\mathrm{test}}2^{-a_n}n^{-1/2}.
\label{eq:feasible-test-beta}
\end{equation}
Taking the negative logarithm gives
\begin{align}
\Dht^\eps(\rho^{\otimes n}\Vert\sigma^{\otimes n})
&\geq a_n+\tfrac12\log n-\log C_{\mathrm{test}}
\label{eq:achievable-logarithm}\\
&=nD(\rho\Vert\sigma)+\sqrt{nV(\rho\Vert\sigma)}\,z_\eps+\tfrac12\log n-c_--\log C_{\mathrm{test}}.
\label{eq:achievability-complete}
\end{align}
The factor $n^{-1/2}$ in \eqref{eq:feasible-test-beta} gives the
positive half-logarithmic term, while the threshold adjustment costs
only a constant. For $\eps\in[\eps_0,\eps_1]\subset(0,1)$, replace
$m_\eps$ by the positive minimum of $\phi$ on
$[\Phi^{-1}(\eps_0)-1,\Phi^{-1}(\eps_1)]$.
One choice of $c_-$ and one sufficiently large blocklength then work
uniformly over that interval.

The construction and error analysis are now complete conditional on
Lemma~\ref{prop:compressed-test}.

\subsection{A trace bound from shifting the cutoff}
\label{subsec:large-small}
The remaining task is the overlap estimate
\eqref{eq:averaged-overlap} in Lemma~\ref{prop:compressed-test}.
We first prove a trace inequality that removes the threshold from its
upper bound. For positive semidefinite $A$ and positive definite $S$,
the inequality compares the compressed overlap with the trace-norm
change $\norm{(I-W)A^{1/2}}_1$ under a contraction $W$ that shifts
the spectrum of $S$ upward by a fixed factor.
Section~\ref{subsec:compressed-estimate} constructs this contraction
on each Schur block and estimates the resulting change.

\begin{lemma}[A bound from shifting the cutoff]
\label{lem:cutoff-shift}
Let $A\geq0$ and $S>0$ act on the same finite-dimensional space. For every
$a\in\mathbb R$, define
\begin{align}
\Pi_a&\coloneqq\ind_{\{S\leq2^{-a}I\}},
\label{eq:shift-cutoff}\\
C_a&\coloneqq\Pi_a A\Pi_a,
&B_a&\coloneqq2^a\Pi_a S\Pi_a.
\label{eq:shift-compressed-pair}
\end{align}
Suppose that a contraction $W$, meaning $\norm{W}\leq1$, and a number
$\gamma>0$ satisfy
\begin{equation}
\Pi_aW=W\Pi_{a+\gamma}
\qquad\text{for every }a\in\mathbb R.
\label{eq:shift-cutoff-covariance}
\end{equation}
Then, for every $a\in\mathbb R$,
\begin{equation}
\Tr[C_a^{1/2}B_a^{1/2}]
\leq\frac{2}{1-2^{-\gamma/2}}
\norm{(I-W)A^{1/2}}_1.
\label{eq:shift-overlap-bound}
\end{equation}
\end{lemma}

The cutoff parameter and the eigenvalue threshold move in opposite
directions. Since $2^{-a-\gamma}<2^{-a}$, the projectors satisfy
\begin{equation}
\Pi_{a+\gamma}\leq\Pi_a,\qquad
\Pi_a\Pi_{a+\gamma}=\Pi_{a+\gamma}\Pi_a=\Pi_{a+\gamma}.
\label{eq:shift-nested-cutoffs}
\end{equation}
This nesting explains the sign in \eqref{eq:shift-cutoff-covariance}.
To interpret the relation, suppose that $S\ket v=s\ket v$ and that $W\ket v$ is
either zero or an eigenvector of $S$ with eigenvalue $2^\gamma s$.
Then
\begin{align}
\Pi_aW\ket v
&=\ind_{\{2^\gamma s\leq2^{-a}\}}W\ket v
\label{eq:shift-cutoff-on-output}\\
&=\ind_{\{s\leq2^{-a-\gamma}\}}W\ket v
=W\Pi_{a+\gamma}\ket v.
\label{eq:shift-cutoff-on-input}
\end{align}
Thus filtering after the upward shift is equivalent to imposing the
smaller input cutoff before the shift. Section~\ref{subsec:compressed-estimate}
will construct $W$ with exactly this action.
The bound \eqref{eq:shift-overlap-bound} then depends on the change of
$A^{1/2}$ under this fixed operator, rather than on the location of the cutoff.

\Needspace{5\baselineskip}
\begin{proof}
We prove the bound in three steps.

\paragraph{Step 1: Compare the square-root traces.}
We compare the total square-root trace $\Tr[C_a^{1/2}]$ before and
after moving the cutoff by $\gamma$.
Since $(\Pi_aA^{1/2})(\Pi_aA^{1/2})^\dagger=C_a$, the trace-norm
identity $\norm{M}_1=\Tr[(MM^\dagger)^{1/2}]$ gives
\begin{align}
\Tr[C_a^{1/2}]
&=\norm{\Pi_aA^{1/2}}_1
\label{eq:shift-root-trace}\\
&=\norm{\Pi_aWA^{1/2}+\Pi_a(I-W)A^{1/2}}_1
\label{eq:shift-root-trace-insertion}\\
&=\norm{W\Pi_{a+\gamma}A^{1/2}+\Pi_a(I-W)A^{1/2}}_1
\label{eq:shift-root-trace-decomposition}\\
&\leq\norm{W\Pi_{a+\gamma}A^{1/2}}_1
     +\norm{\Pi_a(I-W)A^{1/2}}_1
\label{eq:shift-root-trace-triangle}\\
&\leq\Tr[C_{a+\gamma}^{1/2}]
     +\norm{(I-W)A^{1/2}}_1.
\label{eq:shift-root-trace-increment}
\end{align}
Equality \eqref{eq:shift-root-trace-insertion} inserts $I=W+(I-W)$.
Equality \eqref{eq:shift-root-trace-decomposition} then applies
\eqref{eq:shift-cutoff-covariance}.
The next line is the triangle inequality.
The last uses $\norm{W}\leq1$, $\norm{\Pi_a}\leq1$, and the same
trace-norm identity at $a+\gamma$.

\paragraph{Step 2: Bound the last retained interval.}
The projector difference $\Pi_a-\Pi_{a+\gamma}$ selects eigenvalues
of $S$ in $(2^{-a-\gamma},2^{-a}]$.
We will bound its compressed square-root trace
$\Tr[(\Pi_a-\Pi_{a+\gamma})C_a^{1/2}]$ using
\eqref{eq:shift-root-trace-increment}.
First, nesting in \eqref{eq:shift-nested-cutoffs} gives
\begin{align}
(\Pi_{a+\gamma}C_a^{1/2})
(\Pi_{a+\gamma}C_a^{1/2})^\dagger
&=\Pi_{a+\gamma}C_a\Pi_{a+\gamma}
\label{eq:shift-adjoint-product}\\
&=\Pi_{a+\gamma}\Pi_a A\Pi_a\Pi_{a+\gamma}
\label{eq:shift-adjoint-compression}\\
&=\Pi_{a+\gamma}A\Pi_{a+\gamma}
=C_{a+\gamma}.
\label{eq:shift-adjoint-smaller-cutoff}
\end{align}
The first equality takes the adjoint in the reverse order and uses
$C_a^{1/2}C_a^{1/2}=C_a$. No commutation with the smaller projector is needed.

We also compute the Hilbert--Schmidt norms that will enter
Cauchy--Schwarz:
\begin{align}
\norm{\Pi_{a+\gamma}C_a^{1/4}}_2^2
&=\Tr[C_a^{1/4}\Pi_{a+\gamma}^2C_a^{1/4}]
\label{eq:shift-HS-square}\\
&=\Tr[C_a^{1/4}\Pi_{a+\gamma}C_a^{1/4}]
=\Tr[\Pi_{a+\gamma}C_a^{1/2}],
\label{eq:shift-HS-cyclicity}\\
\norm{C_a^{1/4}}_2^2
&=\Tr[C_a^{1/2}].
\label{eq:shift-HS-total}
\end{align}
Here \eqref{eq:shift-HS-cyclicity} uses the projector identity and
trace cyclicity. Because $C_a=\Pi_a A\Pi_a$ vanishes on the orthogonal
complement of $\operatorname{ran}\Pi_a$, its positive square root does too:
\begin{equation}
\Pi_aC_a^{1/2}=C_a^{1/2}=C_a^{1/2}\Pi_a.
\label{eq:shift-root-support}
\end{equation}
Splitting $\Pi_a$ into $\Pi_{a+\gamma}$ and $\Pi_a-\Pi_{a+\gamma}$ therefore gives
\begin{align}
\Tr[\Pi_{a+\gamma}C_a^{1/2}]
&=\Tr[\Pi_aC_a^{1/2}]
  -\Tr[(\Pi_a-\Pi_{a+\gamma})C_a^{1/2}]
\label{eq:shift-boundary-trace-split}\\
&=\Tr[C_a^{1/2}]
  -\Tr[(\Pi_a-\Pi_{a+\gamma})C_a^{1/2}].
\label{eq:shift-boundary-mass}
\end{align}

Using \eqref{eq:shift-adjoint-smaller-cutoff}, factoring
$\Pi_{a+\gamma}C_a^{1/2}
=(\Pi_{a+\gamma}C_a^{1/4})C_a^{1/4}$, and applying Cauchy--Schwarz (see, e.g., \cite[Eq.~(2.2.140)]{KLW26}) now yields
\begin{align}
\Tr[C_{a+\gamma}^{1/2}]
&=\norm{\Pi_{a+\gamma}C_a^{1/2}}_1
\label{eq:shift-boundary-root-norm}\\
&\leq\norm{\Pi_{a+\gamma}C_a^{1/4}}_2\norm{C_a^{1/4}}_2
\label{eq:shift-boundary-CS}\\
&=\sqrt{\Tr[\Pi_{a+\gamma}C_a^{1/2}]\Tr[C_a^{1/2}]}
\label{eq:shift-boundary-CS-traces}\\
&\leq\tfrac12\Tr[\Pi_{a+\gamma}C_a^{1/2}]
      +\tfrac12\Tr[C_a^{1/2}]
\label{eq:shift-boundary-AMGM}\\
&=\Tr[C_a^{1/2}]
  -\tfrac12\Tr[(\Pi_a-\Pi_{a+\gamma})C_a^{1/2}].
\label{eq:shift-boundary-scalar}
\end{align}
Equality \eqref{eq:shift-boundary-CS-traces} uses
\eqref{eq:shift-HS-cyclicity}--\eqref{eq:shift-HS-total}.
Both traces are nonnegative, so \eqref{eq:shift-boundary-AMGM}
is the scalar arithmetic--geometric mean inequality.
The last equality is \eqref{eq:shift-boundary-mass}.
Rearranging \eqref{eq:shift-boundary-scalar} and then
\eqref{eq:shift-root-trace-increment} gives
\begin{align}
\Tr[(\Pi_a-\Pi_{a+\gamma})C_a^{1/2}]
&\leq2\bigl(\Tr[C_a^{1/2}]-\Tr[C_{a+\gamma}^{1/2}]\bigr)
\label{eq:shift-boundary-decrement}\\
&\leq2\norm{(I-W)A^{1/2}}_1.
\label{eq:shift-boundary-bound}
\end{align}
Thus the same trace-norm change bounds the contribution from the
last retained spectral interval at every threshold.

\paragraph{Step 3: Sum the retained intervals.}
To apply \eqref{eq:shift-boundary-bound} below the original cutoff,
we first compare the square roots compressed at different thresholds.
For every real $a'\geq a$, nesting gives
\begin{equation}
\Pi_{a'}\leq\Pi_a,\qquad C_{a'}=\Pi_{a'}C_a\Pi_{a'}.
\label{eq:shift-lower-cutoff}
\end{equation}
The compressed operator $\Pi_{a'}C_a^{1/2}\Pi_{a'}$ is positive
semidefinite, and
\begin{align}
C_{a'}-(\Pi_{a'}C_a^{1/2}\Pi_{a'})^2
&=\Pi_{a'}C_a^{1/2}(I-\Pi_{a'})C_a^{1/2}\Pi_{a'}
\label{eq:shift-root-compression-square}\\
&=\bigl((I-\Pi_{a'})C_a^{1/2}\Pi_{a'}\bigr)^\dagger
  \bigl((I-\Pi_{a'})C_a^{1/2}\Pi_{a'}\bigr)\geq0.
\label{eq:shift-root-compression-positive-square}
\end{align}
Hence $(\Pi_{a'}C_a^{1/2}\Pi_{a'})^2\leq C_{a'}$.
Apply operator monotonicity of the square-root function to these
two positive semidefinite operators (see, e.g.,
\cite[Section~2.2.10]{KLW26}):
\begin{equation}
\Pi_{a'}C_a^{1/2}\Pi_{a'}
=\left[(\Pi_{a'}C_a^{1/2}\Pi_{a'})^2\right]^{1/2}
\leq C_{a'}^{1/2}.
\label{eq:shift-root-compression}
\end{equation}
The equality uses positivity of $\Pi_{a'}C_a^{1/2}\Pi_{a'}$.

For each integer $j\geq0$, the projector difference
$\Pi_{a+j\gamma}-\Pi_{a+(j+1)\gamma}$ selects eigenvalues $s$ of $S$
in $(2^{-a-(j+1)\gamma},2^{-a-j\gamma}]$.
On this interval the eigenvalue of $B_a^{1/2}$ satisfies
\begin{equation}
\sqrt{2^a s}\leq\sqrt{2^a2^{-a-j\gamma}}=2^{-j\gamma/2}.
\label{eq:shift-interval-eigenvalue}
\end{equation}
These interval projectors are mutually orthogonal. Since $S>0$,
the cutoffs eventually fall below its smallest eigenvalue, so only
finitely many of the interval projectors are nonzero and
\begin{equation}
\sum_{j=0}^{\infty}
(\Pi_{a+j\gamma}-\Pi_{a+(j+1)\gamma})=\Pi_a.
\label{eq:shift-interval-resolution}
\end{equation}
All operators in this spectral comparison are functions of $S$.
Equation~\eqref{eq:shift-interval-eigenvalue} therefore gives
\begin{equation}
0\leq B_a^{1/2}\leq
\sum_{j=0}^{\infty}2^{-j\gamma/2}
(\Pi_{a+j\gamma}-\Pi_{a+(j+1)\gamma}).
\label{eq:shift-root-spectral-bound}
\end{equation}
Outside $\operatorname{ran}\Pi_a$, both sides are zero.
To take a trace without requiring commutation with $C_a$, multiply
\eqref{eq:shift-root-spectral-bound} on both sides by $C_a^{1/4}$,
take the trace, and use trace cyclicity:
\begin{align}
\Tr[C_a^{1/2}B_a^{1/2}]
&=\Tr[C_a^{1/4}B_a^{1/2}C_a^{1/4}]
\label{eq:shift-overlap-sandwich}\\
&\leq\sum_{j=0}^{\infty}2^{-j\gamma/2}
\Tr[C_a^{1/4}(\Pi_{a+j\gamma}-\Pi_{a+(j+1)\gamma})C_a^{1/4}]
\label{eq:shift-overlap-congruence}\\
&=\sum_{j=0}^{\infty}2^{-j\gamma/2}
\Tr[(\Pi_{a+j\gamma}-\Pi_{a+(j+1)\gamma})C_a^{1/2}].
\label{eq:shift-overlap-intervals}
\end{align}
For $a'\geq a$, the interval projector
$\Pi_{a'}-\Pi_{a'+\gamma}$ is supported on $\Pi_{a'}$.
Trace cyclicity and \eqref{eq:shift-root-compression} consequently give
\begin{align}
\Tr[(\Pi_{a'}-\Pi_{a'+\gamma})C_a^{1/2}]
&=\Tr[(\Pi_{a'}-\Pi_{a'+\gamma})
\Pi_{a'}C_a^{1/2}\Pi_{a'}]
\label{eq:shift-interval-compression-identity}\\
&\leq\Tr[(\Pi_{a'}-\Pi_{a'+\gamma})C_{a'}^{1/2}].
\label{eq:shift-interval-compression-bound}
\end{align}
Apply this inequality at $a'=a+j\gamma$ in
\eqref{eq:shift-overlap-intervals}, followed by
\eqref{eq:shift-boundary-bound} at the same threshold:
\begin{align}
\Tr[C_a^{1/2}B_a^{1/2}]
&\leq\sum_{j=0}^{\infty}2^{-j\gamma/2}
\Tr[(\Pi_{a+j\gamma}-\Pi_{a+(j+1)\gamma})C_{a+j\gamma}^{1/2}]
\label{eq:shift-overlap-compression}\\
&\leq2\norm{(I-W)A^{1/2}}_1
\sum_{j=0}^{\infty}2^{-j\gamma/2}
\label{eq:shift-overlap-series}\\
&=\frac{2}{1-2^{-\gamma/2}}\norm{(I-W)A^{1/2}}_1.
\label{eq:shift-overlap-geometric}
\end{align}
This proves \eqref{eq:shift-overlap-bound}. 
\end{proof}

Lemma~\ref{lem:cutoff-shift} handles the compression
$C_a=\Pi_aA\Pi_a$ before estimating the trace-norm change
$\norm{(I-W)A^{1/2}}_1$.
Its upper bound is independent of $a$.
After the block substitution in
\eqref{eq:cutoff-block-substitution}--\eqref{eq:block-shift-B-identification},
it will reduce Lemma~\ref{prop:compressed-test} to a weighted sum
of these changes.

\subsection{A spectral shift and its collective variance}
\label{subsec:compressed-estimate}
Lemma~\ref{lem:cutoff-shift} bounds a compressed overlap by the
trace-norm change $\norm{(I-W)A^{1/2}}_1$. We now construct the
contraction $W_\lambda$ for each Schur block and bound the weighted
sum of these changes. The construction and the fluctuation estimate
are separate tasks, so we present them in five steps.

Recall the block operators in \eqref{eq:block-operators} and the
largest eigenvalues $P_\lambda$ of $\rho_\lambda$ in
\eqref{eq:block-top}. For $P_\lambda>0$, set
\begin{equation}
A_\lambda\coloneqq\rho_\lambda/P_\lambda.
\label{eq:shift-normalized-block}
\end{equation}
The largest eigenvalue of $A_\lambda$ is one; its trace need not be one.
All sums involving $A_\lambda$ below omit the labels with
$P_\lambda=0$. For such a label, $\rho_\lambda=0$, so its probability
$m_\lambda\Tr[\rho_\lambda]$ and its compressed operator
$C_{\lambda,a}$ in \eqref{eq:block-compressed-pair} are both zero.
Full operator decompositions still include every label in
$\Lambda_n$, defined in \eqref{eq:schur-label-set}.

Our goal is to choose contractions $W_\lambda$ that shift the spectrum
of $\sigma_\lambda$ by the same fixed factor and satisfy
\begin{equation}
\sum_{\lambda:P_\lambda>0}m_\lambda P_\lambda
\norm{(I-W_\lambda)A_\lambda^{1/2}}_1
\leq\frac{C}{\sqrt n}.
\label{eq:collective-shift-average-goal}
\end{equation}
Here $C>0$ may depend on the fixed states and dimension but is
independent of $n$ and the testing threshold $a$. Steps 1--3 construct
the contractions and explain why \eqref{eq:collective-shift-average-goal}
suffices. Steps 4--5 reduce this bound to the two trace comparisons
proved in Section~\ref{subsec:trace-comparison}.

\paragraph{Step 1: Choose a transition with positive expectation.}
We first identify a one-copy operator $X$ whose expectation
$\Tr[\rho X]$ in the state $\rho$ is positive and whose action
increases an eigenvalue of $\sigma$ by a fixed factor. Its collective action will supply both the spectral shift
and the positive mean used to estimate that shift.
For a one-copy matrix $Y$, define its collective action and its Schur
representation operators by
\begin{equation}
\mathcal L_n(Y)\coloneqq\sum_{s=1}^nY^{(s)},\qquad
U_n\mathcal L_n(Y)U_n^\dagger
=\bigoplus_{\lambda\in\Lambda_n}\mathcal L_\lambda(Y)\otimes I_{m_\lambda}.
\label{eq:block-collective-map}
\end{equation}
Here $Y^{(s)}$ acts as $Y$ on copy $s$ and as the identity elsewhere.
Differentiating \eqref{eq:Schur-decomposition} at $X=I+tY$ gives
\eqref{eq:block-collective-map}. The map $\mathcal L_\lambda$ is linear,
preserves adjoints, and satisfies
\begin{equation}
\Gamma_\lambda(e^Y)=e^{\mathcal L_\lambda(Y)},\qquad
\Gamma_\lambda(R)\mathcal L_\lambda(Y)\Gamma_\lambda(R)^\dagger
=\mathcal L_\lambda(RYR^\dagger)
\label{eq:collective-properties}
\end{equation}
for every $Y$ and every one-copy unitary $R$.
To see these identities directly, operators on distinct tensor factors
commute, so
\begin{equation}
e^{\mathcal L_n(Y)}=(e^Y)^{\otimes n}.
\label{eq:collective-exponential-tensor}
\end{equation}
Conjugating \eqref{eq:collective-exponential-tensor} by $U_n$ and
comparing Schur blocks proves the first identity in
\eqref{eq:collective-properties}. Likewise,
\begin{equation}
R^{\otimes n}\mathcal L_n(Y)(R^\dagger)^{\otimes n}
=\mathcal L_n(RYR^\dagger)
\label{eq:collective-covariance-tensor}
\end{equation}
gives the second identity in \eqref{eq:collective-properties}:
conjugate \eqref{eq:collective-covariance-tensor} by $U_n$ and
compare the blocks using \eqref{eq:Schur-decomposition} and
\eqref{eq:block-collective-map}.

Recall the eigenbasis $(\ket{v_j})_j$ of $\sigma$ and its eigenvalues
$(q_j)_j$ from \eqref{eq:state-spectra}. In this basis,
\begin{equation}
\bra{v_k}[\rho,\sigma]\ket{v_j}
=(q_j-q_k)\bra{v_k}\rho\ket{v_j}.
\label{eq:active-transition-commutator}
\end{equation}
Since $[\rho,\sigma]\ne0$, some nonzero matrix element in
\eqref{eq:active-transition-commutator} connects distinct eigenvalues
of $\sigma$. Hermiticity of $\rho$ allows us to order its indices so
that $q_j>q_k$ and $\bra{v_k}\rho\ket{v_j}\ne0$.
Choose $\theta\coloneqq-\arg(\bra{v_k}\rho\ket{v_j})$, and set
\begin{equation}
X\coloneqq e^{i\theta}\ket{v_j}\bra{v_k},\qquad
\mu\coloneqq\Tr[\rho X]
=|\bra{v_k}\rho\ket{v_j}|>0,\qquad
\gamma\coloneqq\log (q_j/q_k)>0.
\label{eq:block-active-transition}
\end{equation}
The phase makes the expectation $\mu$ real and positive.
The constants $\mu$ and $\gamma$ depend only on the fixed state
pair, independently of $n$, $a$, and $\lambda$. The transition $X$
replaces $\ket{v_k}$ by $\ket{v_j}$ and satisfies
$\sigma X\sigma^{-1}=2^\gamma X$.
Its collective action $\mathcal L_n(X)$ in
\eqref{eq:block-collective-map} has the product-state expectation
\begin{align}
\Tr[\rho^{\otimes n}\mathcal L_n(X)]
&=\sum_{s=1}^n\Tr[\rho^{\otimes n}X^{(s)}]
\label{eq:collective-transition-mean-expand}\\
&=\sum_{s=1}^n\Tr[\rho X]
\prod_{t\ne s}\Tr[\rho]
\label{eq:collective-transition-mean-factorization}\\
&=n\Tr[\rho X]=n\mu.
\label{eq:collective-transition-mean}
\end{align}

\paragraph{Step 2: Obtain the contraction from a polar decomposition.}
The block operator $\mathcal L_\lambda(X)$ in
\eqref{eq:block-collective-map} need not be a contraction. We take
its polar partial isometry $W_\lambda$ and show that it preserves
the same spectral shift. For the repeated polar identities below,
write $J_\lambda$ for this block operator:

\begin{equation}
J_\lambda\coloneqq\mathcal L_\lambda(X),\qquad
J_\lambda=W_\lambda|J_\lambda|,\qquad
|J_\lambda|\coloneqq(J_\lambda^\dagger J_\lambda)^{1/2}.
\label{eq:block-polar-transition}
\end{equation}
Take $W_\lambda=0$ on $\ker J_\lambda$, so $\norm{W_\lambda}\leq1$.
For the one-copy operator $X$ in \eqref{eq:block-active-transition},
the eigenvector relations for $\sigma$ give
\begin{align}
\sigma X\sigma^{-1}
&=e^{i\theta}\sigma\ket{v_j}\bra{v_k}\sigma^{-1}
\label{eq:active-transition-conjugation-expand}\\
&=e^{i\theta}\frac{q_j}{q_k}\ket{v_j}\bra{v_k}
=2^\gamma X.
\label{eq:active-transition-conjugation}
\end{align}
Conjugation acts separately on each tensor factor. Hence
\begin{align}
\sigma^{\otimes n}\mathcal L_n(X)(\sigma^{-1})^{\otimes n}
&=\sum_{s=1}^n(\sigma X\sigma^{-1})^{(s)}
\label{eq:collective-transition-conjugation-expand}\\
&=\sum_{s=1}^n(2^\gamma X)^{(s)}
=2^\gamma\mathcal L_n(X).
\label{eq:collective-transition-conjugation}
\end{align}
Conjugate \eqref{eq:collective-transition-conjugation} by the Schur
unitary $U_n$ in \eqref{eq:Schur-decomposition} and compare its
$\lambda$ blocks using \eqref{eq:block-collective-map}. Since
$\Gamma_\lambda(\sigma^{-1})=\sigma_\lambda^{-1}$, this gives
\begin{equation}
\sigma_\lambda J_\lambda\sigma_\lambda^{-1}=2^\gamma J_\lambda.
\label{eq:block-collective-covariance}
\end{equation}
Multiplying \eqref{eq:block-collective-covariance} on the right by
$\sigma_\lambda$, taking the adjoint, and rearranging gives
\begin{align}
\sigma_\lambda J_\lambda&=2^\gamma J_\lambda\sigma_\lambda,
\label{eq:block-transition-right-covariance}\\
J_\lambda^\dagger\sigma_\lambda
&=2^\gamma\sigma_\lambda J_\lambda^\dagger,
\label{eq:block-transition-adjoint-covariance}\\
\sigma_\lambda J_\lambda^\dagger
&=2^{-\gamma}J_\lambda^\dagger\sigma_\lambda.
\label{eq:block-transition-left-adjoint-covariance}
\end{align}
The scalar $2^\gamma$ is real, and $\sigma_\lambda$ is self-adjoint.
The last and first identities consequently imply
\begin{align}
\sigma_\lambda J_\lambda^\dagger J_\lambda
&=2^{-\gamma}J_\lambda^\dagger\sigma_\lambda J_\lambda
\label{eq:block-transition-square-adjoint-step}\\
&=2^{-\gamma}J_\lambda^\dagger
(2^\gamma J_\lambda\sigma_\lambda)
=J_\lambda^\dagger J_\lambda\sigma_\lambda.
\label{eq:block-transition-square-commutes}
\end{align}
Thus $\sigma_\lambda$ commutes with $|J_\lambda|$ and preserves its
support and kernel. The inverse $|J_\lambda|^{-1}$ is taken on
the support of $|J_\lambda|$ and extended by zero on its kernel.
This operator is also a function of $J_\lambda^\dagger J_\lambda$, so
\begin{equation}
W_\lambda=J_\lambda|J_\lambda|^{-1},\qquad
\sigma_\lambda|J_\lambda|^{-1}=|J_\lambda|^{-1}\sigma_\lambda.
\label{eq:block-polar-support-inverse}
\end{equation}
Using \eqref{eq:block-transition-right-covariance} and then
\eqref{eq:block-polar-support-inverse}, we obtain
\begin{align}
\sigma_\lambda W_\lambda
&=\sigma_\lambda J_\lambda|J_\lambda|^{-1}
\label{eq:block-polar-covariance-insertion}\\
&=2^\gamma J_\lambda\sigma_\lambda|J_\lambda|^{-1}
\label{eq:block-polar-covariance-transition}\\
&=2^\gamma J_\lambda|J_\lambda|^{-1}\sigma_\lambda
=2^\gamma W_\lambda\sigma_\lambda.
\label{eq:block-polar-covariance}
\end{align}
The factor $2^\gamma=q_j/q_k$ thus passes from the one-copy
transition to its collective action and then to its polar partial
isometry. Taking the polar decomposition introduces no additional
spectral factor.

Recall the cutoff projector from \eqref{eq:block-cutoff}:
\begin{equation}
\Pi_{\lambda,a}
=\ind_{\{\sigma_\lambda\leq P_\lambda2^{-a}I\}}.
\label{eq:block-cutoff-recalled}
\end{equation}
If $\sigma_\lambda\ket v=y\ket v$, then
\eqref{eq:block-polar-covariance} says that $W_\lambda\ket v$ is
either zero or an eigenvector of $\sigma_\lambda$ with eigenvalue
$2^\gamma y$. In the next two lines, $\ind$ denotes a scalar
indicator, equal to one when the stated inequality holds and zero
otherwise; the operator indicator in \eqref{eq:block-cutoff-recalled}
is the spectral projector $\Pi_{\lambda,a}$.
For every real $a$, we therefore have
\begin{align}
\Pi_{\lambda,a}W_\lambda\ket v
&=\ind_{\{2^\gamma y\leq P_\lambda2^{-a}\}}
W_\lambda\ket v
\label{eq:block-cutoff-on-shifted-vector}\\
&=\ind_{\{y\leq P_\lambda2^{-(a+\gamma)}\}}
W_\lambda\ket v
\label{eq:block-cutoff-on-input-vector}\\
&=W_\lambda\Pi_{\lambda,a+\gamma}\ket v.
\label{eq:block-cutoff-eigenvector-identity}
\end{align}
Both sides are zero when $W_\lambda\ket v=0$. Applying this
calculation to an eigenbasis of $\sigma_\lambda$ proves
\begin{equation}
\Pi_{\lambda,a}W_\lambda=W_\lambda\Pi_{\lambda,a+\gamma}
\qquad\text{for every }a\in\mathbb R.
\label{eq:block-polar-cutoff-covariance}
\end{equation}
This is the covariance required by Lemma~\ref{lem:cutoff-shift}.

\paragraph{Step 3: Apply the cutoff estimate and keep its fixed constant.}
We now apply the cutoff estimate \eqref{eq:shift-overlap-bound}
with the contraction $W_\lambda$ from
\eqref{eq:block-polar-transition}. It will give an upper bound on
$\Tr[C_{\lambda,a}^{1/2}B_{\lambda,a}^{1/2}]$, with the compressed
operators from \eqref{eq:block-compressed-pair}, that is independent
of the testing threshold $a$. The weighted version of this bound
will reduce the target \eqref{eq:averaged-overlap} to a sum of
trace-norm changes and retain the fixed factor containing $\gamma$.
Recall $A_\lambda=\rho_\lambda/P_\lambda$ from
\eqref{eq:shift-normalized-block}. Apply Lemma~\ref{lem:cutoff-shift}
with the following substitution
for each label with $P_\lambda>0$:
\begin{equation}
A=A_\lambda=\rho_\lambda/P_\lambda,\qquad
S=\sigma_\lambda/P_\lambda,\qquad W=W_\lambda.
\label{eq:cutoff-block-substitution}
\end{equation}
Here $A_\lambda\geq0$, $\sigma_\lambda/P_\lambda>0$, and
$\norm{W_\lambda}\leq1$. The covariance hypothesis is exactly
\eqref{eq:block-polar-cutoff-covariance}. The generic cutoff and
compressed operators in
\eqref{eq:shift-cutoff}--\eqref{eq:shift-compressed-pair} become
\begin{align}
\Pi_a
&=\ind_{\{\sigma_\lambda/P_\lambda\leq2^{-a}I\}}
=\Pi_{\lambda,a},
\label{eq:block-shift-cutoff-identification}\\
C_a
&=\Pi_{\lambda,a}A_\lambda\Pi_{\lambda,a}
=C_{\lambda,a}/P_\lambda,
\label{eq:block-shift-C-identification}\\
B_a
&=2^a\Pi_{\lambda,a}(\sigma_\lambda/P_\lambda)\Pi_{\lambda,a}
=B_{\lambda,a}/P_\lambda.
\label{eq:block-shift-B-identification}
\end{align}
The factor $2^a$ cancels the scale of the retained spectrum:
\begin{equation}
0\leq B_{\lambda,a}
=2^a\Pi_{\lambda,a}\sigma_\lambda\Pi_{\lambda,a}
\leq P_\lambda\Pi_{\lambda,a}
\qquad\text{for every }a\in\mathbb R.
\label{eq:block-weighted-cutoff-bound}
\end{equation}
Each square root contributes a factor $P_\lambda^{-1/2}$, so
\begin{equation}
\Tr[C_a^{1/2}B_a^{1/2}]
=\frac1{P_\lambda}
\Tr[C_{\lambda,a}^{1/2}B_{\lambda,a}^{1/2}].
\label{eq:block-shift-overlap-scaling}
\end{equation}
Multiplying \eqref{eq:shift-overlap-bound} by $P_\lambda$ gives
\begin{equation}
\Tr[C_{\lambda,a}^{1/2}B_{\lambda,a}^{1/2}]
\leq\frac{2P_\lambda\norm{(I-W_\lambda)A_\lambda^{1/2}}_1}{1-2^{-\gamma/2}}.
\label{eq:block-shift-overlap}
\end{equation}
Both $W_\lambda$ and $A_\lambda$ were chosen independently of $a$.
Thus the trace-norm change
$\norm{(I-W_\lambda)A_\lambda^{1/2}}_1$ is also independent of $a$.
Summing \eqref{eq:block-shift-overlap} with the multiplicities gives
\begin{equation}
\sum_\lambda m_\lambda
\Tr[C_{\lambda,a}^{1/2}B_{\lambda,a}^{1/2}]
\leq\frac{2}{1-2^{-\gamma/2}}
\sum_{\lambda:P_\lambda>0}m_\lambda P_\lambda\norm{(I-W_\lambda)A_\lambda^{1/2}}_1.
\label{eq:block-shift-weighted-target}
\end{equation}
The number $\gamma=\log (q_j/q_k)>0$ was fixed in
\eqref{eq:block-active-transition} using only $\rho$ and $\sigma$.
We keep this same $\gamma$ as $n$, $a$, and $\lambda$ vary.
Consequently, $2/(1-2^{-\gamma/2})$ is a finite constant and is
included in $C_{\mathrm{av}}$ in \eqref{eq:average-overlap-final}.
It therefore suffices to prove the weighted bound
\eqref{eq:collective-shift-average-goal}.

\paragraph{Step 4: Bound the polar change by two square-root traces.}
The spectral shift is left multiplication
$A_\lambda^{1/2}\mapsto W_\lambda A_\lambda^{1/2}$. We will bound
its trace-norm change $\norm{(I-W_\lambda)A_\lambda^{1/2}}_1$,
as required in \eqref{eq:collective-shift-average-goal}. Recall that
$J_\lambda=\mathcal L_\lambda(X)$ is the block operator defined in
\eqref{eq:block-polar-transition}. We relate this change to the
centered operators $J_\lambda-n\mu I$ and
$J_\lambda^\dagger-n\mu I$,
using the positive mean $n\mu$ in
\eqref{eq:collective-transition-mean}.
Let $|J_\lambda^\dagger|\coloneqq(J_\lambda J_\lambda^\dagger)^{1/2}$.
The polar identities
$|J_\lambda^\dagger|W_\lambda=J_\lambda$ and
$W_\lambda J_\lambda^\dagger=|J_\lambda^\dagger|$ give
\begin{equation}
(|J_\lambda^\dagger|+n\mu I)(I-W_\lambda)
=(n\mu I-J_\lambda)+W_\lambda(J_\lambda^\dagger-n\mu I).
\label{eq:block-polar-defect-identity}
\end{equation}
The first factor on the left is at least $n\mu I>0$. Its inverse has
norm at most $1/(n\mu)$. Multiplication by this inverse on the left
and by $A_\lambda^{1/2}$ on the right, followed by the triangle inequality and $\norm{W_\lambda}\leq1$, gives
\begin{equation}
\norm{(I-W_\lambda)A_\lambda^{1/2}}_1\leq\frac1{n\mu}
\left(\norm{(J_\lambda-n\mu I)A_\lambda^{1/2}}_1
+\norm{(J_\lambda^\dagger-n\mu I)A_\lambda^{1/2}}_1\right).
\label{eq:block-polar-trace-triangle}
\end{equation}

We introduce one positive semidefinite operator to control both terms and to retain
a simple average in the product state. Summing over all matrix units
gives basis independence and, through \eqref{eq:Q-expanded}, commutation
with $A_\lambda$. These properties let us control $J_\lambda$ in
the $\sigma$ eigenbasis and then apply
Lemma~\ref{lem:null-trace-comparisons} in the $\rho$ eigenbasis.
For a one-copy orthonormal basis $(\ket{e_j})_j$, set
$E_{jk}\coloneqq\ket{e_j}\bra{e_k}$ and define
\begin{align}
Q_n&\coloneqq\sum_{j,k=1}^d
\bigl(\mathcal L_n(E_{jk})-n\Tr[\rho E_{jk}]I\bigr)^\dagger
\bigl(\mathcal L_n(E_{jk})-n\Tr[\rho E_{jk}]I\bigr),
\label{eq:full-centered-square}\\
Q_\lambda&\coloneqq\sum_{j,k=1}^d
\bigl(\mathcal L_\lambda(E_{jk})-n\Tr[\rho E_{jk}]I\bigr)^\dagger
\bigl(\mathcal L_\lambda(E_{jk})-n\Tr[\rho E_{jk}]I\bigr).
\label{eq:block-centered-square-definition}
\end{align}
Both are positive semidefinite, because each summand has the form
$Y^\dagger Y$. Centering the collective decomposition
\eqref{eq:block-collective-map} gives
\begin{equation}
U_n\bigl(\mathcal L_n(E_{jk})-n\Tr[\rho E_{jk}]I\bigr)U_n^\dagger
=\bigoplus_{\lambda\in\Lambda_n}
\bigl(\mathcal L_\lambda(E_{jk})-n\Tr[\rho E_{jk}]I\bigr)
\otimes I_{m_\lambda}.
\label{eq:centered-collective-decomposition}
\end{equation}
Unitary conjugation preserves adjoints and products. Taking the
adjoint times the operator on each side of
\eqref{eq:centered-collective-decomposition}, and then summing over
$j,k$, therefore gives
\begin{equation}
U_nQ_nU_n^\dagger
=\bigoplus_{\lambda\in\Lambda_n}Q_\lambda\otimes I_{m_\lambda}.
\label{eq:centered-square-decomposition}
\end{equation}
We next show that the definitions of $Q_n$ in
\eqref{eq:full-centered-square} and $Q_\lambda$ in
\eqref{eq:block-centered-square-definition} are independent of the
one-copy orthonormal basis used to form the matrix units $E_{jk}$.
In fact, any Hilbert--Schmidt orthonormal operator basis gives the
same two operators. Enumerate the matrix units by
$\beta\in\{1,\ldots,d^2\}$. Any other Hilbert--Schmidt orthonormal
operator basis has the form $F_\alpha=\sum_\beta u_{\alpha\beta}E_\beta$,
where the coefficient matrix $(u_{\alpha\beta})$ is unitary.
Linearity gives
\begin{equation}
\mathcal L_\lambda(F_\alpha)-n\Tr[\rho F_\alpha]I
=\sum_\beta u_{\alpha\beta}
\bigl(\mathcal L_\lambda(E_\beta)-n\Tr[\rho E_\beta]I\bigr).
\label{eq:centered-basis-linearity}
\end{equation}
Expanding the sum of squared operators and using
$\sum_\alpha\overline{u_{\alpha\beta}}u_{\alpha\delta}
=\delta_{\beta\delta}$ therefore gives
\begin{equation}
\sum_\alpha
\bigl(\mathcal L_\lambda(F_\alpha)-n\Tr[\rho F_\alpha]I\bigr)^\dagger
\bigl(\mathcal L_\lambda(F_\alpha)-n\Tr[\rho F_\alpha]I\bigr)
=Q_\lambda.
\label{eq:centered-basis-invariance}
\end{equation}
The same calculation with $\mathcal L_n$ proves basis independence of
$Q_n$.

We may therefore choose $E_{rs}=\ket{v_r}\bra{v_s}$ in the
$\sigma$ eigenbasis. Keep the particular indices $j,k$ selected in
\eqref{eq:block-active-transition}, so that
$X=e^{i\theta}E_{jk}$ and $X^\dagger=e^{-i\theta}E_{kj}$.
Recall also that $J_\lambda=\mathcal L_\lambda(X)$ from
\eqref{eq:block-polar-transition}. The matrix-unit expectations satisfy
\begin{equation}
\Tr[\rho E_{jk}]=e^{-i\theta}\mu,\qquad
\Tr[\rho E_{kj}]=e^{i\theta}\mu.
\label{eq:selected-matrix-unit-means}
\end{equation}
The second identity also follows by complex conjugation of the first,
because $\rho$ is self-adjoint and $\mu$ is real. Linearity and
adjoint preservation of $\mathcal L_\lambda$ now give
\begin{align}
J_\lambda-n\mu I
&=e^{i\theta}\bigl(\mathcal L_\lambda(E_{jk})
-n\Tr[\rho E_{jk}]I\bigr),
\label{eq:selected-transition-centered}\\
J_\lambda^\dagger-n\mu I
&=e^{-i\theta}\bigl(\mathcal L_\lambda(E_{kj})
-n\Tr[\rho E_{kj}]I\bigr).
\label{eq:selected-adjoint-centered}
\end{align}
Taking each adjoint times the corresponding operator cancels its
phase:
\begin{align}
(J_\lambda-n\mu I)^\dagger(J_\lambda-n\mu I)
&=
\bigl(\mathcal L_\lambda(E_{jk})-n\Tr[\rho E_{jk}]I\bigr)^\dagger
\bigl(\mathcal L_\lambda(E_{jk})-n\Tr[\rho E_{jk}]I\bigr),
\label{eq:selected-transition-square}\\
(J_\lambda^\dagger-n\mu I)^\dagger(J_\lambda^\dagger-n\mu I)
&=
\bigl(\mathcal L_\lambda(E_{kj})-n\Tr[\rho E_{kj}]I\bigr)^\dagger
\bigl(\mathcal L_\lambda(E_{kj})-n\Tr[\rho E_{kj}]I\bigr).
\label{eq:selected-adjoint-square}
\end{align}
Since $q_j>q_k$, the indices satisfy $j\ne k$. The right sides of
\eqref{eq:selected-transition-square} and
\eqref{eq:selected-adjoint-square} are consequently two distinct
summands of $Q_\lambda$ in
\eqref{eq:block-centered-square-definition}. Every remaining
summand is positive semidefinite. Discarding those summands proves
\begin{equation}
(J_\lambda-n\mu I)^\dagger(J_\lambda-n\mu I)
+(J_\lambda^\dagger-n\mu I)^\dagger(J_\lambda^\dagger-n\mu I)
\leq Q_\lambda.
\label{eq:block-transition-variance}
\end{equation}

For every operator $Y$ on the representation space $\mathcal U_\lambda$
of the $\lambda$ block, the factorization
$YA_\lambda^{1/2}=(YA_\lambda^{1/4})A_\lambda^{1/4}$ and Cauchy--Schwarz
(see, e.g., \cite[Eq.~(2.2.140)]{KLW26}) imply
\begin{align}
\norm{YA_\lambda^{1/2}}_1
&\leq\norm{YA_\lambda^{1/4}}_2\norm{A_\lambda^{1/4}}_2
\label{eq:block-root-CS-factorization}\\
&=\sqrt{\Tr[A_\lambda^{1/2}Y^\dagger Y]
\Tr[A_\lambda^{1/2}]}.
\label{eq:block-root-CS-traces}
\end{align}
Apply this to the two terms in \eqref{eq:block-polar-trace-triangle}.
The scalar inequality $\sqrt x+\sqrt y\leq\sqrt{2(x+y)}$ and
\eqref{eq:block-transition-variance} give
\begin{equation}
\norm{(I-W_\lambda)A_\lambda^{1/2}}_1\leq\frac{\sqrt2}{n\mu}
\sqrt{\Tr[A_\lambda^{1/2}Q_\lambda]\Tr[A_\lambda^{1/2}]}.
\label{eq:block-polar-trace-variance}
\end{equation}
Only positive powers of $A_\lambda$ occur, so its kernel presents no
difficulty.

The two traces in \eqref{eq:block-polar-trace-variance} are
$\Tr[A_\lambda^{1/2}Q_\lambda]$ and $\Tr[A_\lambda^{1/2}]$.
For the weighted goal \eqref{eq:collective-shift-average-goal}, we
will establish
\begin{align}
\sum_\lambda m_\lambda P_\lambda
\Tr[A_\lambda^{1/2}Q_\lambda]&=O(n),
\label{eq:square-root-moment-average-goal}\\
\sum_\lambda m_\lambda P_\lambda
\Tr[A_\lambda^{1/2}]&=O(1),
\label{eq:square-root-trace-average-goal}
\end{align}
with constants depending only on the fixed states and dimension.
Weighted Cauchy--Schwarz will then combine the factor $1/n$ in
\eqref{eq:block-polar-trace-variance} with
$\sqrt{O(n)O(1)}$ to give $O(n^{-1/2})$.
The next step computes the corresponding averages with $A_\lambda$
in place of $A_\lambda^{1/2}$; Section~\ref{subsec:trace-comparison}
justifies this change of power without introducing a factor that
grows with $n$.

\paragraph{Step 5: Compute the product-state second moments.}
The mean $n\mu$ in \eqref{eq:collective-transition-mean} explains
the denominator in the polar estimate
\eqref{eq:block-polar-trace-variance}. We next compute the size of
the centered fluctuations in $\rho^{\otimes n}$. Since
$\mu=\Tr[\rho X]$ is real, the one-copy centered transition obeys
\begin{equation}
\Tr[\rho(X-\mu I)]
=\Tr[\rho(X-\mu I)^\dagger]=0.
\label{eq:active-transition-centered-mean}
\end{equation}
For distinct tensor positions $s,t\in\{1,\ldots,n\}$,
product-state factorization gives
\begin{align}
\Tr\!\left[\rho^{\otimes n}
(X^{(s)}-\mu I)^\dagger(X^{(t)}-\mu I)\right]
&=\Tr[\rho(X-\mu I)^\dagger]\,
  \Tr[\rho(X-\mu I)]
\label{eq:active-transition-cross-factorization}\\
&=0\qquad(s\ne t).
\label{eq:active-transition-cross-terms}
\end{align}
Expanding the collective square leaves only the $n$ equal-position
terms:
\begin{align}
\Tr\!\left[\rho^{\otimes n}
(\mathcal L_n(X)-n\mu I)^\dagger
(\mathcal L_n(X)-n\mu I)\right]
&=\sum_{s,t=1}^n\Tr\!\left[\rho^{\otimes n}
(X^{(s)}-\mu I)^\dagger(X^{(t)}-\mu I)\right]
\label{eq:collective-transition-variance-expand}\\
&\quad=n\Tr[\rho(X-\mu I)^\dagger(X-\mu I)]
\label{eq:collective-transition-variance-diagonal}\\
&\quad=n\bigl(\Tr[\rho X^\dagger X]-\mu^2\bigr).
\label{eq:collective-transition-variance}
\end{align}
The last equality expands the one-copy square and uses
$\Tr[\rho X]=\Tr[\rho X^\dagger]=\mu$.
The other centered term in
\eqref{eq:block-transition-variance} has the corresponding moment
\begin{equation}
\Tr\!\left[\rho^{\otimes n}
(\mathcal L_n(X)^\dagger-n\mu I)^\dagger
(\mathcal L_n(X)^\dagger-n\mu I)\right]
=n\bigl(\Tr[\rho XX^\dagger]-\mu^2\bigr).
\label{eq:collective-transition-adjoint-variance}
\end{equation}
These are state-weighted second moments. They do not assert
operator-norm closeness of $\mathcal L_n(X)$ to $n\mu I$.

To retain a second moment suitable for both trace comparisons, we
apply the same calculation to every matrix unit in $Q_n$, defined
in \eqref{eq:full-centered-square}. For distinct positions,
\begin{equation}
\Tr\!\left[\rho^{\otimes n}
(E_{jk}^{(s)}-\Tr[\rho E_{jk}]I)^\dagger(E_{jk}^{(t)}-\Tr[\rho E_{jk}]I)\right]=0
\qquad(s\ne t),
\label{eq:product-cross-terms}
\end{equation}
by the factorization in
\eqref{eq:active-transition-cross-factorization}, now with the
centered matrix unit $E_{jk}-\Tr[\rho E_{jk}]I$. Thus
\begin{align}
\Tr[\rho^{\otimes n}Q_n]
&=n\sum_{j,k}\bigl(\Tr[\rho E_{jk}^\dagger E_{jk}]-|\Tr[\rho E_{jk}]|^2\bigr)
\label{eq:product-variance-expand}\\
&=n(d-\Tr[\rho^2]),
\label{eq:product-variance-value}
\end{align}
where $\sum_{jk}E_{jk}^\dagger E_{jk}=dI$ and
$\sum_{jk}|\Tr[\rho E_{jk}]|^2=\Tr[\rho^2]$.

We now express these full-state traces as sums over Schur blocks.
Recall $P_\lambda A_\lambda=\rho_\lambda$ from
\eqref{eq:shift-normalized-block}. The trace of a direct sum is the
sum of its block traces, and $\Tr[I_{m_\lambda}]=m_\lambda$.
The decomposition \eqref{eq:Schur-decomposition}, applied to $\rho$,
therefore gives
\begin{align}
\sum_{\lambda:P_\lambda>0}m_\lambda P_\lambda\Tr[A_\lambda]
&=\sum_{\lambda\in\Lambda_n}m_\lambda\Tr[\rho_\lambda]
\label{eq:block-normalization-expand}\\
&=\Tr[U_n\rho^{\otimes n}U_n^\dagger]
=\Tr[\rho^{\otimes n}]=1.
\label{eq:original-block-averages}
\end{align}
Labels with $P_\lambda=0$ have $\rho_\lambda=0$ and contribute zero.
Multiplying the two decompositions
\eqref{eq:Schur-decomposition} and
\eqref{eq:centered-square-decomposition} block by block gives
\begin{equation}
U_n(\rho^{\otimes n}Q_n)U_n^\dagger
=\bigoplus_{\lambda\in\Lambda_n}
(\rho_\lambda Q_\lambda)\otimes I_{m_\lambda}.
\label{eq:product-state-moment-decomposition}
\end{equation}
The product of the two identity operators on the multiplicity space
is still $I_{m_\lambda}$. Taking the trace and then using
\eqref{eq:product-variance-value}, we obtain
\begin{align}
\sum_{\lambda:P_\lambda>0}m_\lambda P_\lambda
\Tr[A_\lambda Q_\lambda]
&=\sum_{\lambda\in\Lambda_n}m_\lambda\Tr[\rho_\lambda Q_\lambda]
\label{eq:block-moment-expand}\\
&=\Tr[U_n(\rho^{\otimes n}Q_n)U_n^\dagger]
\label{eq:block-moment-unitary-trace}\\
&=\Tr[\rho^{\otimes n}Q_n]
=n(d-\Tr[\rho^2]).
\label{eq:original-block-second-moment}
\end{align}
The weights $m_\lambda P_\lambda$ need not sum to one; the label
probabilities are $m_\lambda P_\lambda\Tr[A_\lambda]$.

The remaining issue is the change from the ordinary traces
$\Tr[A_\lambda]$ and $\Tr[A_\lambda Q_\lambda]$ in
\eqref{eq:original-block-averages} and \eqref{eq:original-block-second-moment} to the square-root traces
$\Tr[A_\lambda^{1/2}]$ and
$\Tr[A_\lambda^{1/2}Q_\lambda]$ in
\eqref{eq:block-polar-trace-variance}. A general comparison based
only on the dimension of the representation space
$\mathcal U_\lambda$ in \eqref{eq:Schur-decomposition} would give
\begin{equation}
\Tr[A_\lambda^{1/2}]
\leq\sqrt{\dim(\mathcal U_\lambda)\Tr[A_\lambda]},
\label{eq:block-root-dimension-bound}
\end{equation}
by scalar Cauchy--Schwarz on the eigenvalues of $A_\lambda$.
The dimension $\dim(\mathcal U_\lambda)$ depends on $n$, so this
estimate introduces a factor
that can spoil the desired scale.

Lemma~\ref{lem:null-trace-comparisons} instead uses the spectra within
the Schur blocks to compare the required traces with constants
independent of $n$ and $\lambda$. Its proof uses geometric decay
of eigenvalue ratios and irreducibility.

\subsection{Two trace comparisons and the averaged overlap}
\label{subsec:trace-comparison}
We now compare the square-root traces in
\eqref{eq:block-polar-trace-variance} with the original-state traces
in \eqref{eq:original-block-averages} and \eqref{eq:original-block-second-moment}. The idea is that moving below
the largest eigenvalue of $\rho_\lambda$ introduces ratios strictly smaller than
one. Their geometric decay controls both the square-root trace and
its $Q_\lambda$ moment. The collective operators
$\mathcal L_\lambda(Y)$ from \eqref{eq:block-collective-map}
suffice: we put their products in a fixed order and use
irreducibility to show that lowering transitions generate the block.

\Needspace{15\baselineskip}
\begin{lemma}[Two comparisons for the $\rho$ block]
\label{lem:null-trace-comparisons}
Let $\rho$ be a density operator on $\mathbb C^d$, with eigenvalues
$p_1\geq\cdots\geq p_d\geq0$. For $n\geq1$, let
$\rho_\lambda=\Gamma_\lambda(\rho)$ be its Schur operators in
\eqref{eq:block-operators}. For each label with
$P_\lambda=\norm{\rho_\lambda}>0$, set
$A_\lambda\coloneqq\rho_\lambda/P_\lambda$ and let $Q_\lambda$ be the positive
operator in \eqref{eq:block-centered-square-definition}.
Define
\begin{equation}
\mathcal I\coloneqq\{(j,k):p_j<p_k\},\qquad
K_\rho\coloneqq\prod_{(j,k)\in\mathcal I}
\left(1-\sqrt{p_j/p_k}\right)^{-1}.
\label{eq:root-trace-constant}
\end{equation}
Every denominator $p_k$ is positive, equal eigenvalues are excluded,
and the empty product is one. Thus $K_\rho$ is finite and depends
only on $\rho$ and $d$. For every such $n,\lambda$,
\begin{align}
\Tr[A_\lambda^{1/2}]&\leq K_\rho\Tr[A_\lambda],
\label{eq:trace-target-root}\\
\Tr[A_\lambda^{1/2}Q_\lambda]
&\leq K_\rho\bigl(\Tr[A_\lambda Q_\lambda]
+2n(d-1)\Tr[A_\lambda]\bigr).
\label{eq:trace-target}
\end{align}
\end{lemma}

\Needspace{5\baselineskip}
\begin{proof}
Fix a label $\lambda$ with $P_\lambda>0$. Starting from the eigenspace
on which $A_\lambda$ acts as the identity, we will apply products of
the operators $\mathcal L_\lambda(\ket{u_j}\bra{u_k})$ from
\eqref{eq:block-collective-map}, where $(\ket{u_j})_j$ is the
eigenbasis of $\rho$ in \eqref{eq:state-spectra}. We will then track
the eigenvalues of $A_\lambda$ and $Q_\lambda$ along this spanning
family. Summing their geometric weights will give both comparisons.

\paragraph{Step 1: Show that $Q_\lambda$ commutes with $A_\lambda$.}
Choose the eigenbasis $(\ket{u_j})_j$ of $\rho$ from
\eqref{eq:state-spectra}, and write
\begin{equation}
E_{jk}\coloneqq\ket{u_j}\bra{u_k},\qquad
L_{jk}\coloneqq\mathcal L_\lambda(E_{jk}),\qquad
\mathcal C_\lambda\coloneqq\sum_{j,k}L_{jk}^\dagger L_{jk}.
\label{eq:uncentered-square}
\end{equation}
Thus $L_{jk}$ is the collective operator from
\eqref{eq:block-collective-map}, now in the $\rho$ eigenbasis.
The one-copy operator replaces $\ket{u_k}$ by $\ket{u_j}$; its
collective action sums this transition over the copies.
For every one-copy unitary $R$, the covariance in
\eqref{eq:collective-properties} gives
\begin{equation}
\Gamma_\lambda(R)\mathcal C_\lambda\Gamma_\lambda(R)^\dagger
=\sum_{j,k}\mathcal L_\lambda(RE_{jk}R^\dagger)^\dagger
\mathcal L_\lambda(RE_{jk}R^\dagger)
=\mathcal C_\lambda.
\label{eq:uncentered-square-invariance}
\end{equation}
The last equality uses the unitary-coordinate calculation in
\eqref{eq:centered-basis-invariance}, with the centering terms omitted. Each eigenspace of
$\mathcal C_\lambda$ is therefore invariant under every
$\Gamma_\lambda(R)$. Irreducibility permits only one eigenvalue,
so $\mathcal C_\lambda$ is scalar by Schur's lemma
\cite[Corollary~2.3.10]{Etingof11}. Its value is not needed.

In this basis, $\Tr[\rho E_{jk}]=p_j\delta_{jk}$, where $\delta_{jk}$ is the
Kronecker delta. Expanding the centered square in
\eqref{eq:block-centered-square-definition} therefore gives
\begin{align}
Q_\lambda&=\mathcal C_\lambda-2n\sum_j p_jL_{jj}
+n^2\sum_jp_j^2I
\label{eq:Q-expanded-diagonal}\\
&=\mathcal C_\lambda-2n\mathcal L_\lambda(\rho)
+n^2\Tr[\rho^2]I.
\label{eq:Q-expanded}
\end{align}
Every tensor summand of $\mathcal L_n(\rho)$ commutes with
$\rho^{\otimes n}$, so this identity shows that $Q_\lambda$ commutes with $A_\lambda$.
Define the largest-eigenvalue subspace and its dimension by
\begin{equation}
G\coloneqq\ker(A_\lambda-I),\qquad d_0\coloneqq\dim G.
\label{eq:top-definitions}
\end{equation}
This is a nonzero subspace preserved by $Q_\lambda$. Starting from $G$ is
useful because $A_\lambda=I$ there: its dimension and its $Q_\lambda$ trace already
contribute to the two traces on the right sides of the desired bounds.
Explicitly, with $Q_\lambda|_G$ denoting the restriction to $G$,
\begin{equation}
d_0\leq\Tr A_\lambda,\qquad \Tr(Q_\lambda|_G)\leq\Tr(A_\lambda Q_\lambda).
\label{eq:top-trace-bounds}
\end{equation}
The contributions from the other joint eigenspaces of $A_\lambda,Q_\lambda$ are
nonnegative. We will bound their contributions by starting in $G$
and applying transitions that lower the $A_\lambda$ eigenvalue.

\paragraph{Step 2: Show that raising transitions annihilate $G$.}
The one-copy identities $\rho E_{jk}=p_jE_{jk}$ and
$E_{jk}\rho=p_kE_{jk}$ imply, on each tensor position and hence on
the Schur block,
\begin{equation}
p_k A_\lambda L_{jk}=p_jL_{jk}A_\lambda.
\label{eq:collective-null-covariance}
\end{equation}
This identity does not divide by an eigenvalue. If $p_j>p_k$ and
$\ket g\in G$, then $A_\lambda\ket g=\ket g$ by
\eqref{eq:top-definitions}. Thus \eqref{eq:collective-null-covariance}
gives $p_jL_{jk}\ket g=p_jL_{jk}A_\lambda\ket g=p_kA_\lambda L_{jk}\ket g$.
Taking norms, using $p_j,p_k\geq0$, and then using $0\leq A_\lambda\leq I$,
we obtain
\begin{equation}
p_j\norm{L_{jk}\ket g}
=p_k\norm{A_\lambda L_{jk}\ket g}
\leq p_k\norm{L_{jk}\ket g}.
\label{eq:raising-vanishes}
\end{equation}
Thus $L_{jk}\ket g=0$: a raising transition cannot move above the
largest eigenvalue. If $p_j=p_k$, then $E_{jk}$ commutes with $\rho$,
so $L_{jk}$ commutes with $A_\lambda$ and preserves $G$. This reasoning also
covers two zero eigenvalues. Only the lowering transitions
$p_j<p_k$, indexed by $\mathcal I$ in
\eqref{eq:root-trace-constant}, can lead out of $G$.

\paragraph{Step 3: Generate a spanning family by ordered lowering transitions.}
First allow arbitrary finite products of all the $L_{jk}$, applied
to vectors in $G$, including the empty product $I$. Their span is
nonzero and invariant under every $L_{jk}$. For each Hermitian
one-copy matrix $H$, the operator $\mathcal L_\lambda(H)$ is a
linear combination of the $L_{jk}$ and preserves this span.
Its exponential $e^{i\mathcal L_\lambda(H)}=\Gamma_\lambda(e^{iH})$
does as well: each power preserves the span, which is closed in
finite dimension. Every unitary is $e^{iH}$ for such
an $H$. Irreducibility therefore makes this span all of
$\mathcal U_\lambda$.

We next put these products in one fixed order: lowering transitions
first, equal-eigenvalue transitions next, and raising transitions
last. Choose any order within each group. The matrix-unit identity
$E_{ij}E_{k\ell}=\delta_{jk}E_{i\ell}$, together with commutation
between distinct tensor positions, gives the swap rule
\begin{equation}
L_{ij}L_{k\ell}
=L_{k\ell}L_{ij}+\delta_{jk}L_{i\ell}-\delta_{\ell i}L_{kj}.
\label{eq:collective-reordering}
\end{equation}
Here all deltas are Kronecker deltas. Any product can be written as
a linear combination of ordered products by the following elementary
induction \cite[Section~13.1]{Etingof20}. Swap an adjacent pair that
is out of order using \eqref{eq:collective-reordering}.
The swapped product has one fewer inversion, meaning one fewer
pair of positions in the wrong order. Each correction term has
one fewer factor. Induction on the number of factors, and then
on the number of inversions at fixed length, completes the reordering.

The rightmost operator acts first. An ordered product with a raising
factor therefore annihilates $G$ by \eqref{eq:raising-vanishes}.
If there are no raising factors, the equal-eigenvalue factors keep
the vector in $G$. It follows that ordered lowering products suffice.
For a tuple $\nu=(\nu_{jk})_{(j,k)\in\mathcal I}$ of nonnegative
integer exponents, define
\begin{equation}
M_\nu\coloneqq\prod_{(j,k)\in\mathcal I}^{\text{fixed order}}
L_{jk}^{\nu_{jk}},\qquad M_0=I.
\label{eq:lowering-products}
\end{equation}
The order is the one just chosen; the factors need not commute.
Moreover, $L_{jk}^{n+1}=0$ for $j\ne k$: in the expansion of
$\bigl(\sum_s E_{jk}^{(s)}\bigr)^{n+1}$, some tensor position
occurs twice, and $E_{jk}^2=0$. Consequently only finitely many products are needed in the
spanning identity
\begin{equation}
\mathcal U_\lambda
=\spanof\bigl\{M_\nu\ket g:\ket g\in G,\;
0\leq\nu_{jk}\leq n\text{ for all }(j,k)\in\mathcal I\bigr\}.
\label{eq:lowering-span}
\end{equation}

\paragraph{Step 4: Track the $A_\lambda$ and $Q_\lambda$ eigenvalues.}
For $(j,k)\in\mathcal I$, define
\begin{equation}
r_{jk}\coloneqq p_j/p_k\in[0,1),\qquad
r^\nu\coloneqq\prod_{(j,k)\in\mathcal I}r_{jk}^{\nu_{jk}},\qquad
\Delta_\nu\coloneqq\sum_{(j,k)\in\mathcal I}(p_k-p_j)\nu_{jk}.
\label{eq:ratios}
\end{equation}
Every denominator is positive, and $0^0=1$. A lowering transition
multiplies an $A_\lambda$ eigenvalue by $r_{jk}$ and increases a $Q_\lambda$
eigenvalue by $2n(p_k-p_j)$. Indeed,
\eqref{eq:collective-null-covariance} and
\eqref{eq:Q-expanded} give
\begin{align}
A_\lambda L_{jk}&=r_{jk}L_{jk}A_\lambda,
\label{eq:lowering-null-eigenvalue}\\
[Q_\lambda,L_{jk}]&=-2n[\mathcal L_\lambda(\rho),L_{jk}]
=2n(p_k-p_j)L_{jk}.
\label{eq:lowering-Q-eigenvalue}
\end{align}
For the second line, use
$\mathcal L_\lambda(\rho)=\sum_i p_iL_{ii}$ and the swap rule
\eqref{eq:collective-reordering}.
Commuting $A_\lambda$ through the factors of $M_\nu$ multiplies the ratios.
The rule $[Q_\lambda,XY]=[Q_\lambda,X]Y+X[Q_\lambda,Y]$ adds the shifts. Thus
\begin{equation}
A_\lambda M_\nu=r^\nu M_\nu A_\lambda,\qquad
[Q_\lambda,M_\nu]=2n\Delta_\nu M_\nu.
\label{eq:lowering-product-identities}
\end{equation}
Because $A_\lambda,Q_\lambda$ commute, choose an orthonormal basis
$\ket{g_1},\ldots,\ket{g_{d_0}}$ of $G$ with
$Q_\lambda\ket{g_i}=\kappa_i\ket{g_i}$ and $\kappa_i\geq0$.
Applying \eqref{eq:lowering-product-identities} gives
\begin{equation}
A_\lambda M_\nu\ket{g_i}=r^\nu M_\nu\ket{g_i},\qquad
Q_\lambda M_\nu\ket{g_i}=(\kappa_i+2n\Delta_\nu)M_\nu\ket{g_i}.
\label{eq:lowering-product-eigenvalues}
\end{equation}
The nonzero vectors in \eqref{eq:lowering-product-eigenvalues}
span the block by \eqref{eq:lowering-span} and are joint eigenvectors
of $A_\lambda,Q_\lambda$. To bound the traces of $A_\lambda^{1/2}$ and $A_\lambda^{1/2}Q_\lambda$, choose
a basis from this family in each joint eigenspace. On such a space,
both operators are scalar multiples of the identity. Its contribution
to either trace is therefore its dimension times the corresponding
scalar weight, even if the selected basis is not orthogonal.
Counting every member of the family can only increase these
nonnegative sums. 

\paragraph{Step 5: Sum the geometric weights.}
The constant $K_\rho$ in \eqref{eq:root-trace-constant} is the
convergent geometric sum
\begin{equation}
K_\rho=\sum_{\nu\geq0}(r^{\nu})^{1/2}
=\prod_{(j,k)\in\mathcal I}(1-\sqrt{r_{jk}})^{-1}.
\label{eq:lowering-geometric-sum}
\end{equation}
Its first moment has an elementary bound:
\begin{align}
\sum_{\nu\geq0}\Delta_\nu(r^{\nu})^{1/2}
&=K_\rho\sum_{(j,k)\in\mathcal I}
\frac{(p_k-p_j)\sqrt{r_{jk}}}{1-\sqrt{r_{jk}}}
\label{eq:geometric-moment}\\
&=K_\rho\sum_{(j,k)\in\mathcal I}(p_j+\sqrt{p_jp_k})
\leq(d-1)K_\rho.
\label{eq:moment-bound}
\end{align}
Each summand is at most $p_j+p_k$, and each unordered pair occurs
at most once; the sum over all unordered pairs is $d-1$.
Zero ratios contribute a factor one and a first moment zero. Equal
eigenvalues are accounted for by the transitions that preserve $G$
and by its dimension. 

Count the nonzero joint eigenvectors in
\eqref{eq:lowering-product-eigenvalues}, then include all pairs
$(\nu,i)$ and extend the finite exponent family to all nonnegative
exponents. A pair giving the zero vector also adds only a nonnegative
number to these upper sums. This gives
\begin{align}
\Tr A_\lambda^{1/2}
&\leq K_\rho d_0\leq K_\rho\Tr A_\lambda,
\label{eq:trace-root}\\
\Tr(A_\lambda^{1/2}Q_\lambda)
&\leq\sum_{\nu\geq0}\sum_{i=1}^{d_0}
(r^{\nu})^{1/2}(\kappa_i+2n\Delta_\nu)
\label{eq:trace-Q-count}\\
&\leq K_\rho\sum_{i=1}^{d_0}\kappa_i+2n(d-1)K_\rho d_0
\label{eq:trace-Q-series}\\
&\leq K_\rho\bigl[\Tr(A_\lambda Q_\lambda)+2n(d-1)\Tr A_\lambda\bigr].
\label{eq:trace-Q-state}
\end{align}
The last line uses \eqref{eq:top-trace-bounds}, with
$\sum_i\kappa_i=\Tr(Q_\lambda|_G)$.
This proves \eqref{eq:trace-target-root}--\eqref{eq:trace-target}.

\end{proof}

\paragraph{Averaging the two trace comparisons.}
Return to all labels with $P_\lambda>0$, with
$A_\lambda=\rho_\lambda/P_\lambda$ as in
\eqref{eq:shift-normalized-block}. Multiply
\eqref{eq:trace-target-root}--\eqref{eq:trace-target} by
$m_\lambda P_\lambda$, and use the exact identities
\eqref{eq:original-block-averages} and \eqref{eq:original-block-second-moment}:
\begin{align}
\sum_\lambda m_\lambda P_\lambda\Tr[A_\lambda^{1/2}]
&\leq K_\rho,
\label{eq:average-root}\\
\sum_\lambda m_\lambda P_\lambda\Tr[A_\lambda^{1/2}Q_\lambda]
&\leq K_\rho\left[n(d-\Tr[\rho^2])+2n(d-1)\right]
\label{eq:average-Q-intermediate}\\
&=K_\rho n(3d-2-\Tr[\rho^2]).
\label{eq:average-Q}
\end{align}
The first weighted sum is bounded independently of $n$, and the second
is bounded by a constant times $n$. 

We return to the trace-norm change
$\norm{(I-W_\lambda)A_\lambda^{1/2}}_1$ in the weighted goal
\eqref{eq:collective-shift-average-goal}. The constants $\mu$ and
$\gamma$ in
\eqref{eq:block-active-transition} are the positive one-copy transition
expectation and the fixed logarithmic shift of eigenvalues of $\sigma_\lambda$,
respectively. Apply weighted Cauchy--Schwarz to the polar estimate
\eqref{eq:block-polar-trace-variance}, with nonnegative weights
$m_\lambda P_\lambda$:
\begin{align}
\sum_\lambda m_\lambda P_\lambda\norm{(I-W_\lambda)A_\lambda^{1/2}}_1
&\leq\frac{\sqrt2}{n\mu}
\sqrt{\left(\sum_\lambda m_\lambda P_\lambda
\Tr[A_\lambda^{1/2}Q_\lambda]\right)
\left(\sum_\lambda m_\lambda P_\lambda
\Tr[A_\lambda^{1/2}]\right)}
\label{eq:average-CS}\\
&\leq\frac{\sqrt2K_\rho}{\mu}
\sqrt{\frac{3d-2-\Tr[\rho^2]}{n}}.
\label{eq:average-defect}
\end{align}
The factor
$n^{-1/2}$ comes from combining the $1/n$ in the polar estimate
with the square root of the order-$n$ variance.

\paragraph{Completing the averaged overlap bound.}
Summing \eqref{eq:block-shift-overlap} with the Schur multiplicities and using
\eqref{eq:average-defect} yields
\begin{align}
\sum_\lambda m_\lambda
\Tr[C_{\lambda,a}^{1/2}B_{\lambda,a}^{1/2}]
&\leq\frac{2}{1-2^{-\gamma/2}}
\sum_\lambda m_\lambda P_\lambda\norm{(I-W_\lambda)A_\lambda^{1/2}}_1
\label{eq:average-overlap-step}\\
&\leq\frac{C_{\mathrm{av}}}{\sqrt n},
\qquad
C_{\mathrm{av}}\coloneqq
\frac{2\sqrt2K_\rho\sqrt{3d-2-\Tr[\rho^2]}}
{\mu(1-2^{-\gamma/2})}.
\label{eq:average-overlap-final}
\end{align}
The constant depends only on the fixed states and dimension, and
not on $n$ or $a$. Blocks with $\rho_\lambda=0$ contribute zero, so the sum may
include every label. This proves Lemma~\ref{prop:compressed-test}
and completes the achievability argument in
Section~\ref{subsec:averaging}.
The contraction $W_\lambda$ is used only in the proof; the measurement
remains the Neyman--Pearson test \eqref{eq:physical-effect}.

\section{Consequences for communication achievability}
\label{sec:communication-consequences}
Having proved Theorem~\ref{thm:third-order}, we now apply its testing
expansion to one-shot coding bounds. The resulting substitutions
improve the achievable logarithmic remainders for several
communication tasks. Fix a finite-dimensional
channel $\mathcal N:A'\to B$, used independently $n$ times. Each
input construction below is fixed as $n$ grows, and the induced
testing pair is assumed to have positive relative entropy variance.
The error tolerance in the one-shot
bounds is slightly smaller than the desired coding error tolerance,
so the uniformity in Theorem~\ref{thm:third-order} is essential.
In particular, a bound with testing tolerance $\eps-\nu$ and penalty
$\log(1/\nu)$, where $0<\nu<\eps$, permits the choice
$\nu=n^{-1/2}$ for sufficiently large $n$.

Fix $\eps\in(0,1)$ and take $n$ sufficiently large that
$\eps-n^{-1/2}>0$. Both error tolerances then lie in a fixed compact
subinterval of $(0,1)$. Taylor expansion of the normal quantile, with
the density $\phi$ from \eqref{eq:normal-functions}, gives
\begin{equation}
\sqrt{nV(\rho\Vert\sigma)}
\big[\Phi^{-1}(\eps-n^{-1/2})-\Phi^{-1}(\eps)\big]
=-\frac{\sqrt{V(\rho\Vert\sigma)}}{\phi(\Phi^{-1}(\eps))}
+O(n^{-1/2}).
\label{eq:coding-quantile-shift}
\end{equation}
Applying the uniform expansion \eqref{eq:third-order-theorem} at
$\eps-n^{-1/2}$ therefore yields
\begin{equation}
\Dht^{\eps-n^{-1/2}}(\rho^{\otimes n}\Vert\sigma^{\otimes n})
-\frac12\log n
=nD(\rho\Vert\sigma)
+\sqrt{nV(\rho\Vert\sigma)}\,\Phi^{-1}(\eps)+O(1).
\label{eq:coding-testing-cancellation}
\end{equation}
The subtracted term $\tfrac12\log n$ in
\eqref{eq:coding-testing-cancellation} equals the penalty
$\log(1/\nu)$ for this choice of $\nu$.

For classical communication, choose a fixed finite ensemble
$(p(x),\tau_{A'}^x)_x$ and define its joint label--output state by
\begin{equation}
\omega_{XB}\coloneqq\sum_x p(x)\proj{x}_X\otimes\mathcal N(\tau_{A'}^x),
\label{eq:coding-classical-state}
\end{equation}
where $(\ket x_X)_x$ is an orthonormal basis for the classical
preparation register. Its marginals are
\begin{equation}
\omega_X\coloneqq\Tr_B[\omega_{XB}],\qquad
\omega_B\coloneqq\Tr_X[\omega_{XB}].
\label{eq:coding-classical-marginals}
\end{equation}
We use the same partial-trace convention for the marginals of the
other bipartite states below. Cheng's one-shot bound has the stated
single-slack form \cite[Proposition~2]{Cheng23}. Applying
\eqref{eq:coding-testing-cancellation} to
$(\omega_{XB},\omega_X\otimes\omega_B)$ gives codes with $M_n$
messages and average decoding error at most $\eps$ for uniformly
distributed messages, such that
\begin{equation}
\log M_n\geq nD(\omega_{XB}\Vert\omega_X\otimes\omega_B)
+\sqrt{nV(\omega_{XB}\Vert\omega_X\otimes\omega_B)}\,
\Phi^{-1}(\eps)-C_{\mathrm c}.
\label{eq:coding-classical-bound}
\end{equation}
Here $C_{\mathrm c}>0$ depends on the fixed channel, ensemble, and
$\eps$, but not on $n$. This is the
classical consequence anticipated in \cite[Eq.~(19)]{Cheng23}.

For entanglement-assisted classical communication, fix a
finite-dimensional shared state $\theta_{RA'}$, where the sender holds $A'$ and the receiver
holds $R$, and set
\begin{equation}
\omega_{RB}\coloneqq(\operatorname{id}_R\otimes\mathcal N)(\theta_{RA'}).
\label{eq:coding-ea-state}
\end{equation}
Here $\operatorname{id}_R$ is the identity channel on $R$.
Entanglement assistance is unrestricted, so the code may use
multiple shared copies of $\theta_{RA'}$.
Cheng's bound \cite[Proposition~4]{Cheng23} gives
\eqref{eq:coding-classical-bound} with $XB$ replaced by $RB$, a
possibly different constant, and the same average-error criterion.
For both pairs, support inclusion follows because the support of a
joint state is contained in the product of its marginal supports;
singular marginals may be restricted to their supports.
These refinements build on the hypothesis-testing and second-order
coding approaches in
\cite{WangRenner12,DattaTomamichelWilde16,AnshuJainWarsi19,QiWangWilde18}.

For quantum communication, fix a normalized pure input state
$\psi_{AA'}$ and set
\begin{equation}
\omega_{AB}\coloneqq(\operatorname{id}_A\otimes\mathcal N)(\psi_{AA'}),
\label{eq:coding-quantum-state}
\end{equation}
where $A$ is the retained auxiliary system. The single-slack bound
of Can and Wilde
\cite[Corollary~4.1]{CanWilde26} uses the pair
$(\omega_{AB},I_A\otimes\omega_B)$. Cheng independently obtains
the corresponding binary-testing achievability bound for
entanglement generation \cite{ChengQuantum26}. The alternative
is positive but is not normalized. Extending
\eqref{eq:optimal-beta}--\eqref{eq:hypothesis-testing-relative-entropy}
to a positive alternative, and setting $d_A\coloneqq\dim\mathcal H_A$
for the Hilbert space $\mathcal H_A$ of system $A$, gives
\begin{equation}
\Dht^\eps\!\left(\omega_{AB}^{\otimes n}\middle\Vert
 (I_A\otimes\omega_B)^{\otimes n}\right)
=\Dht^\eps\!\left(\omega_{AB}^{\otimes n}\middle\Vert
 ((I_A/d_A)\otimes\omega_B)^{\otimes n}\right)-n\log d_A.
\label{eq:coding-normalized-alternative}
\end{equation}
The same normalization subtracts $\log d_A$ from
$D(\omega_{AB}\Vert(I_A/d_A)\otimes\omega_B)$ and leaves
$V(\omega_{AB}\Vert(I_A/d_A)\otimes\omega_B)$ unchanged.
The variance assumption for this application is
$V(\omega_{AB}\Vert(I_A/d_A)\otimes\omega_B)>0$.
Here we use the definitions \eqref{eq:relative-entropy}--\eqref{eq:relative-variance}
also for the positive alternative $I_A\otimes\omega_B$.
Applying \eqref{eq:coding-testing-cancellation}
to the normalized pair in \eqref{eq:coding-normalized-alternative}
therefore gives entanglement generation codes with target dimension
$K_n$ and
\begin{equation}
\log K_n\geq\max\big\{0,\,nD(\omega_{AB}\Vert I_A\otimes\omega_B)
+\sqrt{nV(\omega_{AB}\Vert I_A\otimes\omega_B)}\,
\Phi^{-1}(\eps)-C_{\mathrm q}\big\},
\label{eq:coding-quantum-bound}
\end{equation}
where $C_{\mathrm q}>0$ is independent of $n$. Their output
$\zeta_{L\widehat L}$ obeys
$1-\Tr[\Phi_{L\widehat L}^{K_n}\zeta_{L\widehat L}]\leq\eps$,
where $\Phi_{L\widehat L}^{K_n}$ is the normalized maximally entangled
state of two $K_n$-dimensional systems. This is the entanglement
infidelity criterion. The maximum with zero includes the trivial
dimension-one target, and integer rounding costs only a constant.
The conversion in \cite[Lemma~4.4]{CanWilde26} preserves the
infidelity and loses only a constant in the logarithm of the target
dimension at fixed $\eps$. It therefore extends
\eqref{eq:coding-quantum-bound} from entanglement generation to
entanglement transmission, with a possibly different $C_{\mathrm q}$.
Related finite-resource quantum coding bounds appear in
\cite{BeigiDattaLeditzky16,TomamichelBertaRenes16}.

For private communication, consider a fixed finite input ensemble
through a finite-dimensional wiretap channel $A'\to BE$, with $B$
delivered to the receiver and $E$ to an eavesdropper. The error
criterion requires the decoded message and $E$ to be close in
average trace distance to the correct message and a common
message-independent state $\sigma_E$, with the average taken over
uniform messages \cite[Eq.~(4.3)]{WildePrivate17}.
Theorem~\ref{thm:third-order} sharpens the hypothesis-testing
reliability term in the one-shot bound of
\cite[Eq.~(4.6)]{WildePrivate17}. Its reliability penalty is
$\log(4\eps_1/\eta_1^2)$, where $\eps_1$ is the reliability
allocation and $\eta_1$ its slack. Choosing $\eta_1=n^{-1/2}$
leaves a negative half-logarithmic reliability remainder after
combining this penalty with the positive half-logarithmic testing
term. The smooth max-information secrecy term, its smoothing cost,
and the total privacy-error allocation $\eps_1+\sqrt{\eps_2}$,
where $\eps_2$ is the secrecy allocation, also remain; see also
\cite{WildeTomamichelBerta17}.
Wilde's recent convex-splitting approach also expresses one-shot
bounds for private communication and one-way secret key distillation
in terms of binary hypothesis testing \cite{WildeConvex26}.
Its reliability and secrecy terms must each be treated with their
stated error allocations; an improvement to the reliability term
alone does not remove the secrecy cost. These applications improve
achievable coding guarantees. Determining optimal coding logarithmic terms
for a particular channel additionally requires the appropriate
coding converse and optimization over inputs.

\section{Conclusion}\label{sec:discussion}
Theorem~\ref{thm:third-order} determines the optimal logarithmic
correction to quantum Stein's lemma for fixed finite-dimensional
states with support inclusion and positive relative entropy variance.
For noncommuting states, the measurement applies the Schur transform,
reads its label, and performs the Neyman--Pearson test
\eqref{eq:physical-effect} on the retained subspace of the representation
register. Lemma~\ref{prop:compressed-test} bounds the sum of its
compressed overlaps. The proof combines the geometric trace comparisons
of Lemma~\ref{lem:null-trace-comparisons} with the product-state variance
\eqref{eq:product-variance-value}. The representation-theoretic tools needed for the proof are the
Schur--Weyl decomposition and irreducibility, stated in
Section~\ref{subsec:block-reduction}.

Corollaries~\ref{cor:optimal-error-factors} and
\ref{cor:sample-complexity} express the result as an optimal second
error probability determined up to constant factors and a required
number of copies determined up to an additive constant. The latter
expansion includes both the square-root correction and the
$\log\log(1/\delta)$ correction to asymmetric sample complexity.
Section~\ref{sec:communication-consequences} applies the same testing
refinement to classical, entanglement-assisted classical, quantum,
and private communication. The one-shot bounds with a single
logarithmic error slack give lower bounds on logarithmic message or
entanglement dimensions with a bounded remainder. The private
bound retains its reliability penalty and separate secrecy costs.
Determining optimal coding refinements also requires matching
converses for the corresponding communication task.

The Schur transform $U_n$ in \eqref{eq:Schur-decomposition}
has efficient circuit implementations \cite{BCH06,BCH07}. Unitary Schur sampling retains the measured label
$\lambda$ and the quantum state on $\mathcal U_\lambda$, while discarding
the multiplicity register; the streaming construction of
Cervero-Mart\'in, Man\v{c}inska, and Theil \cite{CMT24} therefore supplies
the registers needed by \eqref{eq:full-test}.
Weak Schur sampling, which records only $\lambda$, is sufficient for
many spectrum-testing problems \cite{KeylWerner01,ODonnellWright21,
CerveroMancinska23}, but the present test also uses the state within
$\mathcal U_\lambda$.
Additional full-transform constructions include practical and
elementary qubit circuits \cite{KirbyStrauch18,WillsStrelchuk24},
high-dimensional circuits \cite{Krovi19,BurchardtEtAl25}, and a recent
qubit construction with improved depth \cite{PrakashEtAl26}.
For the high-dimensional construction, we use the corrected analysis
in \cite{BurchardtEtAl25}. These results concern implementation of
$U_n$; implementing the state-dependent effect $\Theta_{\lambda,a}$ in \eqref{eq:physical-effect}
at the precision required for an exponentially small second error
probability is a separate task.

The testing expansion has a bounded remainder, which need not converge.
A sharper constant would require finer information about the optimal
measurement, including possible arithmetic dependence. 
Determining uniform versions of the averaged trace
estimates, or the optimal bounded correction for specified state pairs,
are further questions. The known converse in Appendix~\ref{app:converse}
uses only the Cauchy--Schwarz inequality and the normal approximation.

\section*{Acknowledgments}
\addcontentsline{toc}{section}{Acknowledgments}
Mark M. Wilde acknowledges support from the School of Electrical and Computer Engineering at Cornell University. Arick Grootveld acknowledges support from the College of Electrical Engineering and Computer Science as well as the Institute for Quantum Information Sciences (IQIS) at Syracuse University. 

\paragraph{Use of artificial intelligence.}
OpenAI's ChatGPT assisted with development of the proof, literature checks, preparation and revision of the exposition, and internal mathematical and editorial review of the manuscript. Responsibility for the content rests with the authors.

\label{main-text-end}
\par\Needspace{10\baselineskip}
\renewcommand{\bibsection}{\section*{\refname}\addcontentsline{toc}{section}{\refname}}
\bibliographystyle{unsrtnat}
\bibliography{quantum-stein-third-order}
\par\Needspace{10\baselineskip}
\appendix
\addtocontents{toc}{\protect\setcounter{tocdepth}{1}}

\section{The known converse}\label{app:converse}
Achievability in \eqref{eq:achievability-complete} gives the lower bound on the testing divergence. For completeness, this appendix proves the matching upper bound of \cite[Proposition~6.7]{CL26} from the harmonic inequality of \cite[Proposition~3.2(2)]{JOPS12}.\label{subsec:harmonic-converse}

The converse must constrain every binary measurement, including a joint measurement of all copies. A weighted Cauchy--Schwarz inequality converts its two error probabilities into a soft threshold of the score in \eqref{eq:NS-score}. The interval estimate \eqref{eq:interval-concentration} compares this soft threshold with the sharp classical threshold.

\begin{lemma}[Harmonic lower bound on the weighted error]\label{lem:harmonic-converse}
Let $\rho,\sigma$ be finite-dimensional density operators with $\supp\rho\subseteq\supp\sigma$. Let $X$ have the probability distribution $P$ in \eqref{eq:NS-distributions}, and set $Z\coloneqq z(X)$ as in \eqref{eq:NS-score}. For every effect $0\leq T\leq I$ and every $a\in\mathbb R$,
\begin{equation}
\Tr[(I-T)\rho]+2^a\Tr[T\sigma]
\geq\E\!\left[\frac1{1+2^{Z-a}}\right].
\label{eq:harmonic-converse}
\end{equation}
For tensor powers, $Z$ is replaced by $S_n$ from \eqref{eq:sum-score}.
\end{lemma}

This is the harmonic lower bound in \cite[Proposition~3.2(2)]{JOPS12}. We include the elementary proof, so the converse requires no operator inequality beyond basic properties of an effect.

\begin{proof}
Restrict to $\supp\sigma$, which leaves the two error probabilities
unchanged; hence all eigenvalues $q_j$ of $\sigma$ are positive.
For positive numbers $x,y$ and complex numbers $b,c$, Cauchy--Schwarz gives
\begin{equation}
x|b|^2+y|c|^2\geq\frac{xy}{x+y}|b+c|^2.
\label{eq:weighted-scalar-CS}
\end{equation}
Use the eigenbases in \eqref{eq:state-spectra} and substitute
\begin{align}
x&=p_i,&y&=2^a q_j,\label{eq:harmonic-CS-weights}\\
b&=\langle u_i|(I-T)|v_j\rangle,&
c&=\langle u_i|T|v_j\rangle.
\label{eq:harmonic-CS-amplitudes}
\end{align}
Summing the left side over $i,j$ gives
\begin{align}
\Tr[(I-T)^2\rho]+2^a\Tr[T^2\sigma]
&\leq\Tr[(I-T)\rho]+2^a\Tr[T\sigma],
\label{eq:effect-squares}
\end{align}
because $T^2\leq T$ and $(I-T)^2\leq I-T$. Since $b+c=\braket{u_i}{v_j}$, the summed right side is
\begin{equation}
\sum_{i,j}\frac{p_i2^a q_j}{p_i+2^a q_j}|\braket{u_i}{v_j}|^2
=\E\!\left[\frac1{1+2^{Z-a}}\right].
\label{eq:harmonic-scalar-sum}
\end{equation}
Terms with $p_i=0$ contribute zero to \eqref{eq:harmonic-scalar-sum}; the scalar inequality extends to them by continuity. This proves \eqref{eq:harmonic-converse}.
\end{proof}

\begin{proof}[Converse in Theorem~\ref{thm:third-order}]
We compare the harmonic lower bound \eqref{eq:harmonic-converse}
with a normal probability, raise the likelihood threshold by a
constant, and obtain a lower bound on the second error probability.

\paragraph{Step 1: Compare the harmonic and sharp thresholds.}
For $S_n$ in \eqref{eq:sum-score}, define
\begin{equation}
H_n(a)\coloneqq\E\!\left[\frac1{1+2^{S_n-a}}\right].
\label{eq:logistic-smoothing}
\end{equation}
For every real $s,a$, the difference from a sharp threshold satisfies
\begin{equation}
\left|\frac1{1+2^{s-a}}-\ind_{\{s<a\}}\right|
\leq2^{-|s-a|}.
\label{eq:soft-threshold-envelope}
\end{equation}
Each event $\{k\leq|S_n-a|<k+1\}$ is contained in two unit intervals.
The fixed-width estimate \eqref{eq:interval-concentration}, including its closed-interval version, therefore gives
\begin{align}
\left|H_n(a)-\Prob\{S_n<a\}\right|
&\leq\E[2^{-|S_n-a|}]\label{eq:soft-threshold-error}\\
&\leq\sum_{k=0}^{\infty}2^{-k}
\Prob\{k\leq|S_n-a|<k+1\}\label{eq:soft-threshold-shells}\\
&\leq\frac{4C_{\mathrm{int}}}{\sqrt n}.
\label{eq:smoothed-BE-1}
\end{align}
Combining this bound with \eqref{eq:Berry-Esseen}, and defining $B'\coloneqq B+4C_{\mathrm{int}}$, yields
\begin{equation}
\left|H_n(a)-\Phi\!\left(\frac{a-nD(\rho\Vert\sigma)}{\sqrt{nV(\rho\Vert\sigma)}}\right)\right|
\leq\frac{B'}{\sqrt n}
\quad\text{for every }a\in\mathbb R.
\label{eq:smoothed-BE-2}
\end{equation}
\paragraph{Step 2: Raise the threshold by a constant.}
Let $c_+>0$ be a constant to be chosen below, and put
\begin{equation}
a_n^+\coloneqq nD(\rho\Vert\sigma)+\sqrt{nV(\rho\Vert\sigma)}\,\Phi^{-1}(\eps)+c_+.
\label{eq:converse-threshold}
\end{equation}
Write $z_\eps\coloneqq\Phi^{-1}(\eps)$ and let
$m_\eps^+\coloneqq\min_{u\in[z_\eps,z_\eps+1]}\phi(u)>0$,
where $\phi$ is the normal density in \eqref{eq:normal-functions}.
For sufficiently large $n$,
$c_+/\sqrt{nV(\rho\Vert\sigma)}\leq1$, so integration of this density gives
\begin{equation}
\Phi\!\left(z_\eps+\frac{c_+}{\sqrt{nV(\rho\Vert\sigma)}}\right)-\eps
\geq\frac{m_\eps^+c_+}{\sqrt{nV(\rho\Vert\sigma)}}.
\label{eq:converse-normal-slack}
\end{equation}
Choose $c_+$ so that
$c\coloneqq m_\eps^+c_+/\sqrt{V(\rho\Vert\sigma)}-B'>0$.
Equations~\eqref{eq:smoothed-BE-2} and
\eqref{eq:converse-normal-slack} then give
$H_n(a_n^+)\geq\eps+c/\sqrt n$.
\paragraph{Step 3: Bound the second error probability.}
Applying \eqref{eq:harmonic-converse} to the tensor-power states
shows that every test with first error probability at most $\eps$
obeys
\begin{align}
\beta(T)&\geq2^{-a_n^+}\big(H_n(a_n^+)-\eps\big)\label{eq:converse-beta-1}\\
&\geq\frac{c2^{-a_n^+}}{\sqrt n}.
\label{eq:converse-beta-2}
\end{align}
Taking negative logarithms proves the upper bound in \eqref{eq:third-order-theorem}. The same compact-quantile argument used after \eqref{eq:achievability-complete} makes the remainder uniform in $\eps$ on compact subintervals. This proves the known sharp converse of \cite[Proposition~6.7]{CL26} and completes Theorem~\ref{thm:third-order}.
\end{proof}

\section{Proof of the sample-complexity expansion}
\label{app:sample-complexity}
Corollary~\ref{cor:sample-complexity} translates the testing expansion
\eqref{eq:third-order-theorem} into the minimum number of copies
$n_\star(\eps,\delta)$ defined in
\eqref{eq:sample-complexity-definition}. We prove this translation
by first solving the expansion for a real number of copies and then
bounding the change required to obtain an integer.

\begin{proof}[Proof of Corollary~\ref{cor:sample-complexity}]
We first justify the minimum in
\eqref{eq:sample-complexity-definition}, then invert the real expansion
and control integer rounding.

\paragraph{Step 1: Establish finiteness and monotonicity.}
The variance assumption implies $D(\rho\Vert\sigma)>0$: equality
in nonnegativity of relative entropy would give $\rho=\sigma$ and
hence $V(\rho\Vert\sigma)=0$. Replacing an $n$-copy effect $T$ by
$T\otimes I$ preserves both error probabilities, so
$\beta_{n+1}^\star(\eps)\leq\beta_n^\star(\eps)$. Moreover,
\eqref{eq:optimal-beta-factors-upper} implies
$\beta_n^\star(\eps)\to0$, so the minimum in
\eqref{eq:sample-complexity-definition} is finite.

\paragraph{Step 2: Invert the three explicit terms.}
To invert \eqref{eq:third-order-theorem}, extend its explicit terms
to real $x>0$ by defining
\begin{equation}
g(x)\coloneqq xD(\rho\Vert\sigma)
+\sqrt{xV(\rho\Vert\sigma)}\,\Phi^{-1}(\eps)
+\frac12\log x.
\label{eq:copy-inversion-function}
\end{equation}
Let $r_\delta$ be the proposed real approximation to the number of
copies:
\begin{equation}
\begin{aligned}
r_\delta\coloneqq{} \frac{\log(1/\delta)}{D(\rho\Vert\sigma)}
-\frac{\sqrt{V(\rho\Vert\sigma)}\,\Phi^{-1}(\eps)}
       {D(\rho\Vert\sigma)^{3/2}}
  \sqrt{\log(1/\delta)}
-\frac{\log \bigl(\log(1/\delta)\bigr)}
        {2D(\rho\Vert\sigma)}.
\end{aligned}
\label{eq:copy-inversion-candidate}
\end{equation}
The first term dominates as $\delta\downarrow0$, so
$r_\delta\to\infty$. Taylor expansion of the square root and
logarithm in \eqref{eq:copy-inversion-candidate} gives
\begin{align}
\sqrt{r_\delta}
&=\sqrt{\frac{\log(1/\delta)}{D(\rho\Vert\sigma)}}
-\frac{\sqrt{V(\rho\Vert\sigma)}\,\Phi^{-1}(\eps)}
       {2D(\rho\Vert\sigma)}+o(1),
\label{eq:copy-inversion-square-root}\\
\log r_\delta
&=\log \bigl(\log(1/\delta)\bigr)
-\log D(\rho\Vert\sigma)+o(1).
\label{eq:copy-inversion-logarithm}
\end{align}
Substituting these two identities into
\eqref{eq:copy-inversion-function}, the terms proportional to
$\sqrt{\log(1/\delta)}$ and
$\log \bigl(\log(1/\delta)\bigr)$ cancel. The remaining difference is
\begin{equation}
g(r_\delta)-\log(1/\delta)
=-\frac{V(\rho\Vert\sigma)\,[\Phi^{-1}(\eps)]^2}
        {2D(\rho\Vert\sigma)}
-\frac12\log D(\rho\Vert\sigma)+o(1).
\label{eq:copy-inversion-residual}
\end{equation}
Consequently, \eqref{eq:third-order-theorem} and
\eqref{eq:copy-inversion-residual} give a constant $K>0$ such that
\begin{align}
\big|\Dht^\eps(\rho^{\otimes n}\Vert\sigma^{\otimes n})-g(n)\big|
&\leq K\qquad\text{for all sufficiently large $n$},
\label{eq:copy-inversion-testing-error}\\
\big|g(r_\delta)-\log(1/\delta)\big|
&\leq K\qquad\text{for all sufficiently small $\delta$}.
\label{eq:copy-inversion-real-error}
\end{align}
\paragraph{Step 3: Bound the error after integer rounding.}
The derivative of $g$ in \eqref{eq:copy-inversion-function} satisfies
\begin{equation}
g'(x)=D(\rho\Vert\sigma)
+\frac{\sqrt{V(\rho\Vert\sigma)}\,\Phi^{-1}(\eps)}{2\sqrt x}
+\frac{\log e}{2x}
\longrightarrow D(\rho\Vert\sigma)>0.
\label{eq:copy-inversion-derivative}
\end{equation}
Choose a constant $b>4K/D(\rho\Vert\sigma)$ and define the integer
brackets
\begin{equation}
n_-\coloneqq\lfloor r_\delta-b\rfloor,
\qquad n_+\coloneqq\lceil r_\delta+b\rceil.
\label{eq:copy-inversion-brackets}
\end{equation}
For sufficiently small $\delta$, the derivative in
\eqref{eq:copy-inversion-derivative} is at least
$D(\rho\Vert\sigma)/2$ between $n_-$ and $n_+$. Thus
\eqref{eq:copy-inversion-testing-error}--\eqref{eq:copy-inversion-real-error}
give
\begin{align}
\Dht^\eps(\rho^{\otimes n_-}\Vert\sigma^{\otimes n_-})
&\leq\log(1/\delta)+2K-\frac{bD(\rho\Vert\sigma)}2
<\log(1/\delta),
\label{eq:copy-inversion-lower-bracket}\\
\Dht^\eps(\rho^{\otimes n_+}\Vert\sigma^{\otimes n_+})
&\geq\log(1/\delta)-2K+\frac{bD(\rho\Vert\sigma)}2
>\log(1/\delta).
\label{eq:copy-inversion-upper-bracket}
\end{align}
By \eqref{eq:hypothesis-testing-relative-entropy}, these inequalities
mean that $n_-$ copies fail the second-error constraint and $n_+$
copies meet it. Monotonicity of $\beta_n^\star(\eps)$ therefore gives
$n_-<n_\star(\eps,\delta)\leq n_+$. The two integers in
\eqref{eq:copy-inversion-brackets} differ from $r_\delta$ by at most
$b+1$, which proves \eqref{eq:sample-complexity-expansion}.
\end{proof}

\end{document}